\documentclass[11pt,twoside]{article}
\usepackage[T1]{fontenc}
\usepackage[utf8]{inputenc}
\usepackage{fullpage}
\usepackage{microtype}
\usepackage{amsmath,amssymb,amsfonts,amsthm,mathtools}
\usepackage{graphicx}
\usepackage{booktabs,longtable,tabularx,array}
\usepackage[dvipsnames]{xcolor}
\usepackage{enumitem}
\usepackage[numbers,sort&compress]{natbib}
\usepackage{caption}
\usepackage{subcaption}
\usepackage{float}
\usepackage[section]{placeins}
\usepackage{nicefrac}
\usepackage{url}
\usepackage[framemethod=TikZ]{mdframed}
\usepackage[colorlinks,linkcolor=magenta,citecolor=blue,urlcolor=blue]{hyperref}
\usepackage[capitalise,noabbrev]{cleveref}

\makeatletter
\long\def\@makecaption#1#2{
        \vskip 0.8ex
        \setbox\@tempboxa\hbox{\small {\bf #1.} #2}
        \parindent 1.5em
        \dimen0=\hsize
        \advance\dimen0 by -3em
        \ifdim \wd\@tempboxa >\dimen0
                \hbox to \hsize{
                        \parindent 0em
                        \hfil
                        \parbox{\dimen0}{\def\baselinestretch{0.96}\small
                                {\bf #1.} #2
                                }
                        \hfil}
        \else \hbox to \hsize{\hfil \box\@tempboxa \hfil}
        \fi
        \vskip 0.8ex
        }
\makeatother

\theoremstyle{definition}

\setlist{itemsep=2pt,topsep=4pt}

\floatstyle{ruled}
\newfloat{procedure}{ht}{lop}
\floatname{procedure}{Algorithm}
\crefname{procedure}{Algorithm}{Algorithms}
\Crefname{procedure}{Algorithm}{Algorithms}

\newcommand{\ket}[1]{\lvert #1\rangle}
\newcommand{\bra}[1]{\langle #1\rvert}
\newcommand{\braket}[2]{\langle #1\vert #2\rangle}
\newcommand{\expect}[1]{\langle #1\rangle}
\newcommand{\cre}[1]{a^{\dagger}_{#1}}
\newcommand{\ann}[1]{a^{\vphantom{\dagger}}_{#1}}
\newcommand{\rf}{\Phi}
\newcommand{\Ezero}{E_0}
\newcommand{\Nalpha}{N_\alpha}
\newcommand{\Nbeta}{N_\beta}

\newcommand{\startrefnote}{Starting determinant taken from Ref.~\cite{zhai2026}: the Hartree--Fock solution of the
isomer that they selected by its coupled-cluster energy, recomputed with PySCF from their published initial guess
(\cref{sec:si-start})}

\newcommand{\Cb}{C_b}
\newcommand{\Cmat}{C^{(b)}}
\newcommand{\Fp}{F_p}
\newcommand{\Fsix}{F_6}
\newcommand{\west}{w_{\mathrm{est}}}

\newcommand{\femoco}{FeMoCo}
\newcommand{\mHa}{mHa}
\newcommand{\EFlag}{\ensuremath{-22140.397198}}

\newcommand{\DFlag}{6{,}500}
\newcommand{\FlagIsomer}{BS7-235}
\newcommand{\FlagIsomerLetter}{BS7-C}
\newcommand{\EPrev}{\ensuremath{-22140.396133}}
\newcommand{\DPrev}{18{,}000}
\newcommand{\PrevIsomer}{BS8-237}
\newcommand{\PrevIsomerLetter}{BS8-E}

\newcommand{\MarginPrev}{1.065}

\newcommand{\EqRatioMin}{3.6}
\newcommand{\EqRatioMax}{3.8}

\newcommand{\DChemAcc}{393{,}000}
\newcommand{\GPUhScaleUp}{41}

\newcommand{\CPUhPrevTotal}{2{,}768{,}994}

\newcommand{\CPUhPrevRecordTwoPasses}{634{,}880}

\newcommand{\CertMinutes}{7.5}
\newcommand{\SwitchBondDiff}{\ensuremath{4\times10^{-13}}}
\newcommand{\NormDev}{\ensuremath{1.7\times10^{-14}}}
\newcommand{\StateGB}{5.46}
\newcommand{\StoredNumbersM}{682}
\newcommand{\StateTestString}{\texttt{31322131312333133123230323132112133333\allowbreak 13323323323223213223113323131113333131}}
\newcommand{\FixturePerm}{2, 0, 4, 1, 3}
\newcommand{\FixtureAgree}{\ensuremath{4\times10^{-15}}}
\newcommand{\MisreadingShiftMin}{0.038}
\newcommand{\NMisreadings}{6}
\newcommand{\DomDetWeight}{0.25}

\newcommand{\AblTotal}{11.7}
\newcommand{\AblTotalLoc}{37.2}
\newcommand{\AblTotalLUO}{44.9}
\newcommand{\AblCriterion}{0.9}
\newcommand{\AblReference}{5.1}
\newcommand{\AblPlacement}{2.9}
\newcommand{\AblRelax}{2.8}
\newcommand{\ProdGainFirst}{11.7}
\newcommand{\ProdGainLast}{6.2}

\newcommand{\SameSolverRatioLocMin}{3.5}
\newcommand{\SameSolverRatioLocMax}{3.7}
\newcommand{\SameSolverRatioOOMin}{1.54}
\newcommand{\SameSolverRatioOOMax}{1.60}
\newcommand{\SameSolverLUOGainFourH}{45.3}
\newcommand{\SameSolverLocMinusLUOFourH}{7.7}
\newcommand{\SameSolverLUODTop}{1{,}600}
\newcommand{\SameSolverLUOGainTop}{25.9}
\newcommand{\SameSolverRatioLUOMin}{4.2}
\newcommand{\SameSolverRatioLUOMax}{4.3}

\newcommand{\SameSolverRatioLUOEightEMin}{3.2}
\newcommand{\SameSolverRatioLUOEightEMax}{3.4}
\newcommand{\SameSolverLUOEightEDTop}{800}
\newcommand{\FwdRatioLUOMin}{4.0}
\newcommand{\FwdRatioLUOMax}{4.5}
\newcommand{\FwdRatioLUOEightEMin}{3.0}
\newcommand{\FwdRatioLUOEightEMax}{3.4}
\newcommand{\FwdDiffLUOMin}{0.1}
\newcommand{\FwdDiffLUOMax}{3.3}
\newcommand{\FwdDiffLUORestMax}{0.7}
\newcommand{\LUORatioMin}{3.0}
\newcommand{\LUORatioMax}{4.5}
\newcommand{\NAngles}{3{,}501}
\newcommand{\FUHFStart}{0.830}
\newcommand{\FUHFOpt}{0.538}
\newcommand{\FNOStart}{0.424}
\newcommand{\FNOOpt}{0.314}
\newcommand{\FPlaced}{0.310}
\newcommand{\TOneUHF}{0.55 and 0.74}
\newcommand{\TOneNO}{0.16 and 0.17}
\newcommand{\MechRefOO}{0.60}
\newcommand{\MechRefNO}{0.79}
\newcommand{\MechChanOO}{0.31}
\newcommand{\MechChanNO}{0.07}
\newcommand{\MechEntOO}{1.20}
\newcommand{\MechEntNO}{0.82}
\newcommand{\RelaxGainFirst}{2.06}
\newcommand{\RelaxGainSecond}{0.49}
\newcommand{\RelaxGainThird}{0.22}
\newcommand{\WEstFlag}{0.82}
\newcommand{\WTrueFlag}{0.79}

\newcommand{\EUHF}{\ensuremath{-22139.990392}}
\newcommand{\ECampaign}{\ensuremath{-22140.389890}}
\newcommand{\DCampaign}{2{,}800}
\newcommand{\GapCampaign}{6.2}
\newcommand{\DFwdCampaign}{10{,}000}
\newcommand{\EFwdCampaign}{\ensuremath{-22140.388807}}
\newcommand{\GainFwdCampaign}{1.083}
\newcommand{\CostPctFwdCampaign}{2.2}

\newcommand{\KcalGapPrevExtrap}{8.76}
\newcommand{\GapPrevExtrap}{14.0}

\newcommand{\EExtrapPrev}{\ensuremath{-22140.410097}}

\newcommand{\FlopExponentPublished}{3.0}

\newcommand{\SameSolverCostLUOMin}{76}
\newcommand{\SameSolverCostLUOMax}{82}

\newcommand{\SameSolverCostLUOEightEMin}{34}
\newcommand{\SameSolverCostLUOEightEMax}{38}
\newcommand{\FwdCostLUOMin}{62}
\newcommand{\FwdCostLUOMax}{90}
\newcommand{\FwdCostLUOEightEMin}{27}
\newcommand{\FwdCostLUOEightEMax}{39}

\newcommand{\WallHoursPrevSweep}{137.8}
\newcommand{\NodesPrevSweep}{24}

\newcommand{\NIsomers}{35}

\newcommand{\NRefTargets}{34}
\newcommand{\NPatterns}{1{,}190}
\newcommand{\RefExceptionIsomer}{BS4-257}
\newcommand{\RefExceptionGap}{2.66}
\newcommand{\DEightKIsomers}{BS10-146, BS7-235, BS8-237 and BS8-236}
\newcommand{\DEightKLowestUHFIsomers}{BS7-235 and BS8-236}
\newcommand{\EUHFPrevOwn}{\ensuremath{-22139.983774}}
\newcommand{\EUHFPrevRef}{\ensuremath{-22139.981193}}
\newcommand{\UHFGapPrevRef}{2.58}

\newcommand{\EUHFPrevOther}{\ensuremath{-22139.982499}}
\newcommand{\EFlagMoreSweeps}{\ensuremath{-22140.397253}}

\newcommand{\EPrevIsoOwn}{\ensuremath{-22140.395459}}
\newcommand{\DPrevIsoOwn}{6{,}500}
\newcommand{\GapPrevIsoOwn}{0.674}
\newcommand{\EqRatioPrevIsoMin}{2.5}
\newcommand{\EqRatioPrevIsoMax}{2.7}
\newcommand{\EPrevIsoRef}{\ensuremath{-22140.398639}}

\newcommand{\DPrevIsoRef}{9{,}000}
\newcommand{\MarginPrevIsoRef}{2.506}
\newcommand{\KcalMarginPrevIsoRef}{1.57}

\newcommand{\EPrevIsoRefSixFive}{\ensuremath{-22140.396280}}
\newcommand{\MarginPrevIsoRefSixFive}{0.147}
\newcommand{\GapFlagPrevIsoRefSixFive}{0.918}
\newcommand{\MarginSameDPrevIsoRef}{8.898}
\newcommand{\KcalMarginSameDPrevIsoRef}{5.58}

\newcommand{\WallHoursNine}{8.25}

\newcommand{\GPUhNineCert}{5.3}

\newcommand{\DFlagNine}{9{,}000}
\newcommand{\EFlagNine}{\ensuremath{-22140.399466}}

\newcommand{\MarginPrevNine}{3.333}
\newcommand{\KcalMarginPrevNine}{2.09}
\newcommand{\MarginSameNine}{4.613}
\newcommand{\KcalMarginSameNine}{2.89}
\newcommand{\GainNineFlag}{2.268}
\newcommand{\DiffFlagPrevIsoNine}{0.827}
\newcommand{\WallHoursNineFlag}{8.11}

\newcommand{\GPUhNineFlagCert}{5.5}

\newcommand{\DBest}{9{,}000}

\newcommand{\KcalGapBestExtrap}{6.67}
\newcommand{\GapBestExtrap}{10.6}
\newcommand{\GapExtrapCutPct}{24}
\newcommand{\PairGapTop}{0.82}
\newcommand{\DCommonPairTop}{6{,}500}
\newcommand{\PairGapSurvey}{1.16}
\newcommand{\EqRatioPrevIsoRefMin}{2.8}
\newcommand{\EqRatioPrevIsoRefMax}{3.0}
\newcommand{\CCSDGapPrevOwnProgram}{5.2}
\newcommand{\NSurvey}{35}
\newcommand{\DSurvey}{2{,}800}
\newcommand{\NSurveyBelow}{35}
\newcommand{\NSurveyBelowNO}{33}
\newcommand{\NIsomersBelowNO}{34}
\newcommand{\NSurveyRef}{27}

\newcommand{\SurveySpearman}{0.95}

\newcommand{\CostPctNine}{12.5}
\newcommand{\LUOCostPctMin}{1}
\newcommand{\LUOCostPctMax}{4}
\newcommand{\SurveyCostPct}{18}
\newcommand{\BSFiveADSurveyGap}{0.93}
\newcommand{\BSFiveADFourK}{4{,}000}
\newcommand{\BSFiveAEFourK}{\ensuremath{-22140.361867}}
\newcommand{\BSFiveAMarginFourK}{3.821}
\newcommand{\BSFiveAGPUh}{34.7}
\newcommand{\BSOneStepTwoRise}{12.2}
\newcommand{\BSOneNODFourKGap}{3.672}
\newcommand{\BSOneGainFourH}{30.1}
\newcommand{\BSOneUHFEarlyD}{1{,}600}
\newcommand{\BSOneUHFEarlyE}{\ensuremath{-22140.327925}}
\newcommand{\BSOneUHFEarlyMargin}{1.357}
\newcommand{\BSOneUHFD}{2{,}800}
\newcommand{\BSOneUHFE}{\ensuremath{-22140.337577}}
\newcommand{\BSOneUHFMargin}{11.009}
\newcommand{\ScreenedIsomers}{BS5-457 and BS1-567}
\newcommand{\ScreenedStandardGap}{0.9 and 9.3}
\newcommand{\ScreenedGain}{2.5 and 11.0}
\newcommand{\ScreenedStandardTopD}{4{,}000}
\newcommand{\ScreenedStandardTopDiff}{$-3.8$ and $+3.7$}
\newcommand{\ScreenedOverSurvey}{3.5 and 20.3}
\newcommand{\ScreenedSearchGPUh}{3.5 and 5.7}
\newcommand{\ScreenedLadderGPUh}{13.1 and 15.3}
\newcommand{\ScreenedShare}{27\% and 37\%}
\newcommand{\ScreenedTotalGPUh}{17.4 and 21.7}
\newcommand{\ScreenedNOIsomer}{BS5-457}
\newcommand{\ScreenedUHFIsomer}{BS1-567}
\newcommand{\ScreenedNOUHFAbove}{23}
\newcommand{\ScreenedNOOneRunMin}{1.6}
\newcommand{\ScreenedNOOneRunMax}{5.8}
\newcommand{\ScreenedNOControl}{3.7}
\newcommand{\ScreenedNOOverPilot}{9.5}
\newcommand{\ScreenedUHFOneRunMin}{24.9}
\newcommand{\ScreenedUHFOneRunMax}{26.6}
\newcommand{\IsoCostMedian}{21}
\newcommand{\IsoBasisGPUhMedian}{0.8}
\newcommand{\IsoBasisMinutesMedian}{50}
\newcommand{\IsoWallMedian}{2.3}
\newcommand{\NIsoCost}{32}
\newcommand{\IsoCostPrevMedian}{30{,}300}

\newcommand{\IsoWallPrevMedian}{157}
\newcommand{\IsoSweepsPrev}{48}

\newcommand{\ReproGap}{1.27}
\newcommand{\SeedSpreadPlaced}{5.9}
\newcommand{\SeedSpreadFull}{1.7}

\newcommand{\CampaignHours}{23.5}
\newcommand{\CampaignGPUMemGB}{80}
\newcommand{\CampaignCPUCores}{48}
\newcommand{\CampaignPauseMinutes}{37}

\newcommand{\ClaimOOBound}{\ensuremath{-22140.372317}}
\newcommand{\ClaimRCBound}{\ensuremath{-22140.379479}}

\newcommand{\ClaimRCFirstD}{1{,}200}
\newcommand{\ClaimRCGain}{7.162}

\newcommand{\BruecknerLossMin}{8}
\newcommand{\BruecknerLossMax}{15}
\newcommand{\BruecknerFOnce}{0.309}
\newcommand{\BruecknerF}{0.292}
\newcommand{\BruecknerTOne}{0.01}
\newcommand{\PackageFreeGain}{0.4}
\newcommand{\PackageFreePilotD}{200}
\newcommand{\PilotGainFifty}{2.8}
\newcommand{\PilotGainHundred}{3.7}
\newcommand{\PilotGainFourH}{5.6}
\newcommand{\MatchedGapBefore}{11.7}
\newcommand{\MatchedGapAfter}{11.9}
\newcommand{\MatchedDriftMax}{0.05}
\newcommand{\RunScatterMin}{0.1}
\newcommand{\RunScatterMax}{0.5}
\newcommand{\MeanFieldLowUHFGapMax}{0.9}
\newcommand{\MeanFieldLowUHFLossMin}{10.5}
\newcommand{\MeanFieldLossMax}{30.6}
\newcommand{\MeanFieldSameIsomerLoss}{1.1 and 18.4}

\newcommand{\FragOrbMin}{13}
\newcommand{\FragOrbMax}{18}
\newcommand{\FragSingletWeight}{0.20}

\newcommand{\RespNOPred}{2.7, 28.5 and 86.8}
\newcommand{\RespNODMRG}{3.8, 27.0 and 90.8}

\newcommand{\HostMemPeakTB}{1.15}
\newcommand{\FeNumbering}{1, 4, 3, 2, 5, 7, 6}
\newcommand{\FeOneSpinIsomer}{BS5-456}

\newcommand{\FeOneSpinSixteenH}{+3.51}
\newcommand{\FeOneSpinDropped}{+1.74}
\newcommand{\NUnfrustrated}{22}
\newcommand{\NFrustrated}{13}
\newcommand{\LateCrosserThreeSteps}{BS5-367}
\newcommand{\NSurveyNotLate}{31}
\newcommand{\SurveyGainOtherMin}{2.5}
\newcommand{\SurveyGainOtherMax}{11.8}
\newcommand{\SurveyGainOtherMedian}{7.8}
\newcommand{\SurveyGainLateMin}{3.1}
\newcommand{\SurveyGainLateMax}{20.0}
\newcommand{\NLateCrossers}{4}
\newcommand{\NFeSmall}{11}
\newcommand{\NFeSmallOne}{4}
\newcommand{\NFeSmallOther}{7}
\newcommand{\FeSmallBelow}{2.7}
\newcommand{\FeAbrupt}{0.5}
\newcommand{\FeSmallMin}{1.59}
\newcommand{\FeSmallMax}{2.69}
\newcommand{\FeRestMin}{3.09}
\newcommand{\FeFullIsomers}{BS3-134 and BS3-123}
\newcommand{\NFeStates}{48}
\newcommand{\NFeLadders}{7}
\newcommand{\FeLadderOther}{BS3-124}
\newcommand{\FeSpinBFiveBBefore}{+3.50}
\newcommand{\FeSpinBFiveBAfter}{+1.73}
\newcommand{\FeSpinBFiveBFinal}{+1.59}

\newcommand{\FeStepBFiveB}{15.7}

\newcommand{\FeRefFiveAMaxChange}{0.03}
\newcommand{\NFeRefStates}{7}
\newcommand{\NFeStatesAll}{55}
\newcommand{\SsqFlagNine}{10.27}
\newcommand{\SsqPrevNine}{10.71}
\newcommand{\SsqReleased}{10.75}
\newcommand{\SsqPure}{3.75}
\newcommand{\SsqUHF}{17.88}
\newcommand{\SurveyTopThreeSpread}{0.60}
\newcommand{\NSurveyOwn}{8}
\newcommand{\NSurveyUnstable}{7}
\newcommand{\NSurveyTwoOps}{34}
\newcommand{\SurveyOneOpIsomers}{BS8-237}
\newcommand{\NCertTwoOps}{93}
\newcommand{\CertTwoOpsMaxDiff}{\ensuremath{4\times10^{-12}}}
\newcommand{\ExtrapFlagHigher}{0.18}
\newcommand{\ExtrapPrevLower}{0.88}
\newcommand{\ExtrapFlagShift}{0.55}
\newcommand{\ExtrapPrevShift}{1.70}
\newcommand{\ExtrapFlagReach}{\ensuremath{1.8\times10^{5}}}
\newcommand{\ExtrapPrevReach}{\ensuremath{2.3\times10^{5}}}
\newcommand{\ExtrapFlagReachAlt}{\ensuremath{2.1\times10^{5}}}
\newcommand{\ExtrapPrevReachAlt}{\ensuremath{1.4\times10^{5}}}
\newcommand{\ExtrapWorkPct}{5.5}

\begin{document}

\begin{center}
{\bf{\LARGE{New Record Variational Energy Certificate for \femoco{} via an AI-Discovered Orbital Basis}}}

\vspace*{.2in}

{\large{
\begin{tabular}{ccccc}
Shang Li$^{\diamond,\star}$ & Muheng Li$^{\diamond,\star}$ & Mohan Jiang$^{\dagger,\ddagger}$ & Dequan Wang$^{\dagger,\ddagger}$ & Wenlong Mou$^{\diamond,\star}$
\end{tabular}
}

\vspace*{.15in}

\begin{tabular}{c}
University of Toronto$^{\diamond}$ \quad Vector Institute for Artificial Intelligence$^{\star}$ \\
Shanghai Jiao Tong University$^{\dagger}$ \quad Shanghai Innovation Institute$^{\ddagger}$
\end{tabular}
}

\vspace*{.15in}

\begin{abstract}
We asked two teams of AI agents to tighten the ground-state energy bound for
the 76-orbital model of nitrogenase's iron--molybdenum cofactor (\femoco{}). Although the exact energy
is unknown, each trial wavefunction gives a verifiable upper bound. One team discovered response
compression, a method for choosing orbitals in density matrix renormalization group (DMRG) calculations.
Small-scale DMRG selects a reference determinant. Coupled-cluster amplitudes then guide orbital rotations
and ordering to reduce entanglement. These orbitals set a new variational record: at half the bond
dimension ($D=\DFlagNine$ versus $\DPrev$), our double-precision energy was \MarginPrevNine~\mHa{}
(\KcalMarginPrevNine~kcal/mol) below the previous best.
For two spin configurations, the basis reached the energies of published localized orbitals at
\LUORatioMin{}--\LUORatioMax{} times smaller $D$, or
\mbox{\LUOCostPctMin{}--\LUOCostPctMax\%} of the operations per pass under cubic scaling.
At $D=\DSurvey$, energies fell below published $D=5{,}000$ values for all \NIsomers{} starting
configurations, with additional screening for two.

\end{abstract}
\end{center}

\section{Introduction}
\label{sec:intro}

Can artificial intelligence (AI) agents discover a better algorithm for a problem whose exact
solution is unknown? In quantum chemistry, the variational principle gives the agents a way to judge
their own progress. Each trial wavefunction has an energy at least as high as the ground-state energy
in the same particle-number sector. Of two competing ideas, the one that produces the lower
energy gives the tighter upper bound. A saved wavefunction also lets others check the result without repeating the search.

We chose the iron--molybdenum cofactor (\femoco{}, $\mathrm{[MoFe_7S_9C]}$)
of nitrogenase. At this site the enzyme converts atmospheric dinitrogen to ammonia under ambient
conditions, in contrast to the high temperatures and pressures of the Haber--Bosch
process~\cite{reiher2017,li2019femoco,zhai2026}. Crystallography and spectroscopy have established the atomic
structure, but the electronic
ground state remains difficult to describe~\cite{li2019femoco,sharma2014,li2019pcluster}. Eight
open-shell metal centers couple through bridging sulfides and an interstitial carbide. Large local
spins coexist with charge delocalization over metal $d$ and ligand orbitals. Active-space models
of this cluster~\cite{reiher2017,li2019femoco} have become benchmarks for comparing classical
many-body methods with fault-tolerant quantum phase estimation~\cite{vonburg2021,lee2023,legeza2026}.

We asked two teams of four agents to invent a method for obtaining a lower variational energy for
the 113-electron, 76-orbital model of Li et al.~\cite{li2019femoco} (the LLDUC model). Its
$S_z=3/2$ sector contains about $10^{35}$ basis states. We supplied the Hamiltonian, the sector
and published results against which to measure progress. The agents chose what to change, wrote
the algorithms and tested their proposals. One team discovered a way to represent the electronic
state more compactly by changing the orbitals. We call the method \emph{response compression} (RC).
We subsequently used the orbitals from the search in a larger calculation that lowered the published
variational record.

Earlier work used agents to fit exchange--correlation functionals to reference
data~\cite{duston2026,chandrasekhar2026}, accelerate existing solvers~\cite{ladeq2026}
and tune state-preparation protocols~\cite{calderon2026}. The last two studies tested their
methods on small systems with known reference energies. For \femoco{}, the distinction
between an estimate and the energy of an explicit state matters. Zhai et al.~\cite{zhai2026} combined coupled-cluster calculations
with the density matrix renormalization group (DMRG) and extrapolation to estimate the ground-state
energy to chemical accuracy. Their lowest variational energy lay \GapPrevExtrap~\mHa{} above their
extrapolated DMRG estimate for the same spin configuration. Neither the extrapolation nor the
truncated coupled-cluster energy carries a one-sided guarantee. The agents could narrow this gap
by improving the variational bound without assuming that either estimate was exact.

Why can a change of orbitals help? DMRG~\cite{white1992,white1999,chan2011} represents a wavefunction as a
matrix product state (MPS) on a chain of orbitals. The bond dimension $D$ limits the number of
states retained at each cut of the chain. A rotation of the orbitals preserves the spectrum of
the Hamiltonian, but it can change how much entanglement a cut must carry and hence the $D$
needed to reach a given energy~\cite{chan2011,xiang2024}. At fixed system size, the leading cost
of a DMRG sweep scales as $D^3$. Zhai et al.~\cite{zhai2026} estimated that reaching chemical accuracy variationally
in their localized orbitals would require $D\approx\DChemAcc$.

Orbitals localized in space can still have strong correlations across a cut of the chain.
Ordering the orbitals by mutual information~\cite{rissler2006,barcza2011} or a genetic
algorithm~\cite{olivares2015,zhai2026} changes which correlations cross each cut. Optimizing the
orbitals themselves on correlated states can also lower the energy or entanglement, at the cost
of repeated many-body calculations~\cite{krumnow2016,mate2023,friesecke2024,li2025emo}.
The agents found a way to evaluate many possible rotations and orderings between such calculations.
In the standard RC construction, a small DMRG calculation identifies a reference determinant.
For that reference, coupled-cluster amplitudes estimate which cuts are spanned by the strongest
electronic excitations. The same amplitudes can be transformed to score each trial rotation.
After two orbital relaxations at small $D$, the orbitals remain fixed as $D$ increases.

On two broken-symmetry spin configurations, the RC basis reduces the bond dimension needed to match
energies in published localized orbitals by factors of \LUORatioMin{} to \LUORatioMax{}.
At $D=\DFlagNine$, half the bond dimension of the previous record, our lowest double-precision
energy lies \MarginPrevNine~\mHa{} below that record.
At $D=\DSurvey$, the standard RC construction gives lower energies than the published
$D=5{,}000$ calculations for \NSurveyBelowNO{} of the \NIsomers{} broken-symmetry starting
configurations. For the remaining two, we screened additional bases at $D\le 400$ and
obtained lower energies at $D=\DSurvey$ in both cases.

\section{Results}
\label{sec:results}

\subsection{The agents' search for a lower variational energy}
\label{sec:results-discovery}

For the LLDUC Hamiltonian $H$ in the sector $(\Nalpha,\Nbeta)=(58,55)$, the energy
$E[\psi]=\bra{\psi}H\ket{\psi}/\braket{\psi}{\psi}$ of any nonzero trial state in the sector
bounds the lowest eigenvalue $\Ezero$ from above (\cref{sec:si-model}). The lowest published
variational energy was \EPrev~Ha, obtained by Zhai et al.~\cite{zhai2026} with spin-unrestricted
DMRG (UDMRG) at $D=\DPrev$ starting from spin configuration \PrevIsomer{}.

Each team had \CampaignHours{} hours on four H100 GPUs to develop a new method of its choice.
The team that obtained the tighter bound developed \emph{response compression} (RC),
a method for choosing and ordering the orbitals in DMRG. The agents scored candidate
bases with coupled-cluster amplitudes and tested them by comparing DMRG energies.
At $D=\ClaimRCFirstD$, their first reported bound in the RC basis was
\ClaimRCBound~Ha, \ClaimRCGain~\mHa{} below their earlier bound of \ClaimOOBound~Ha
in an orbital-optimized basis at the same $D$.
\Cref{sec:agents} describes the search and \cref{tab:stages} lists the agents'
contributions.

At the end of the search, the team's \FlagIsomer{} state at $D=\DCampaign$ had a
double-precision energy of \ECampaign~Ha, still \GapCampaign~\mHa{} above the published
$D=\DPrev$ record. Yet this energy was already \GainFwdCampaign~\mHa{} below that
obtained by Zhai et al.~\cite{zhai2026} for the same spin configuration at
$D=\DFwdCampaign$ on their forward sweep schedule (\cref{sec:si-controls}).
Under cubic scaling in $D$, this suggested that the RC basis could reach a comparable
energy with only $(\DCampaign/\DFwdCampaign)^3\approx\CostPctFwdCampaign\%$ of the
operations per one-way pass. This comparison motivated us to keep the team's orbitals
fixed and continue the calculation at larger $D$.

\subsection{The RC basis reduces the bond dimension at fixed energy}
\label{sec:ablation}

To construct the RC basis, the agents formed a reference determinant from the most
occupied natural orbitals of a $D=400$ DMRG state. A coupled-cluster calculation
with singles and doubles (CCSD) supplied the excitation amplitudes. At each cut of
the orbital chain, the agents summed the squared amplitudes of all excitations
crossing that cut. They rotated and reordered the orbitals to minimize $\Fsix$, a
smooth approximation to the largest of these sums. They then relaxed the orbitals
at $D=200$ and $400$ and kept them fixed at larger $D$ (\cref{sec:rc}).

\begin{figure}[!ht]
\centering
\includegraphics[width=\textwidth]{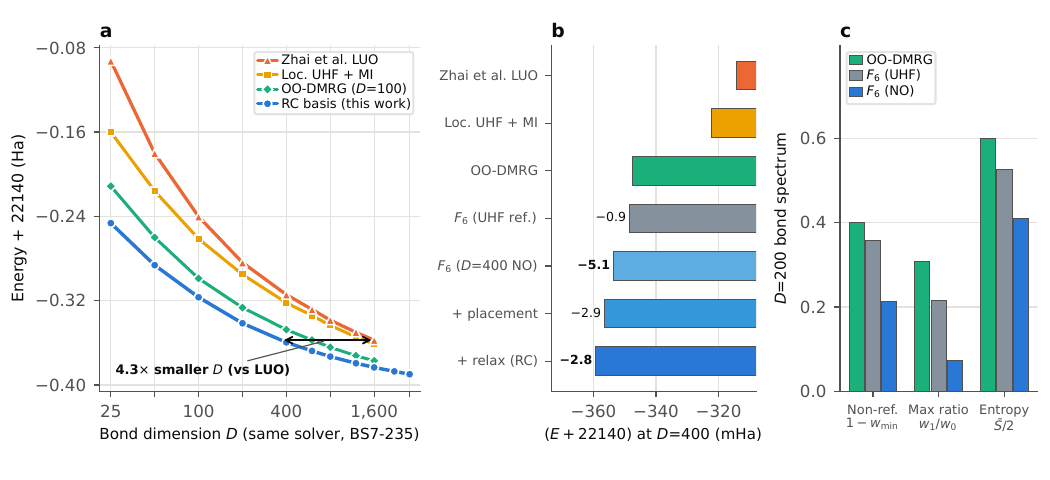}
\caption{The RC basis reaches a given energy at smaller bond dimension on \FlagIsomer{}.
\textbf{a}, Energies from the same two-site $\mathrm{U}(1)\times\mathrm{U}(1)$ DMRG solver,
evaluated in double precision. The arrow connects equal energies on the LUO and RC
curves at LUO $D=\SameSolverLUODTop$ (logarithmic $D$ axis). The other curves use
split-localized UHF orbitals in mutual-information order and the OO basis.
\textbf{b}, Energies at $D=400$ during basis construction (\cref{tab:ablation}).
Numbers give the change from the preceding row in \mHa{}.
\textbf{c}, Bond spectra at $D=200$ for OO and for $\Fsix$ optimization with the UHF
and natural-orbital (NO) references. At each cut, $w_0$ is the largest Schmidt weight
in the sector with the same spin-resolved electron counts on the left as the reference
determinant, and $w_1$ is the largest remaining weight across all sectors.
The bars show $1-\min w_0$, $\max(w_1/w_0)$ and half the mean von Neumann entropy
over all cuts, from left to right.}
\label{fig:mechanism}
\end{figure}

With the same DMRG solver on \FlagIsomer{}, the RC basis at $D=400$ gave a lower
energy than the localized unrestricted orbitals (LUO) of Zhai et al.~\cite{zhai2026}
at $D=\SameSolverLUODTop$ (\cref{fig:mechanism}a). We started each calculation from
the product state of its own basis. At matched energies, LUO required
\SameSolverRatioLUOMin{}--\SameSolverRatioLUOMax{} times the RC bond dimension on
\FlagIsomer{} and \SameSolverRatioLUOEightEMin{}--\SameSolverRatioLUOEightEMax{}
times on \PrevIsomer{} (\cref{tab:scaling}). Using the published LUO forward sweeps
up to $D=5{,}000$ gave ratios of \FwdRatioLUOMin{}--\FwdRatioLUOMax{} and
\FwdRatioLUOEightEMin{}--\FwdRatioLUOEightEMax{}, respectively (\cref{tab:forward}).
Under cubic scaling in $D$, we estimate that each one-way pass in the RC basis
requires \LUOCostPctMin{}--\LUOCostPctMax\% of the LUO operations at equal energy.

On \FlagIsomer{}, the largest energy decrease between successive steps of the RC
construction came from changing the reference (\cref{fig:mechanism}b).
At $D=400$, minimizing $\Fsix$ with the natural-orbital reference gave an energy
\AblReference~\mHa{} below that obtained with the unrestricted Hartree--Fock (UHF)
reference. Optimizing the orbital order and then relaxing the orbitals lowered the
energy by a further \AblPlacement{} and \AblRelax~\mHa{}, respectively.

The states on \FlagIsomer{} showed less entanglement even before orbital ordering
and relaxation
(\cref{fig:mechanism}c). At $D=200$, the mean von Neumann entropy across the cuts
was \MechEntOO{} in the orbital-optimized DMRG basis (OO) and \MechEntNO{} after
minimizing $\Fsix$ with the natural-orbital reference. The minimum reference weight
across the chain rose from \MechRefOO{} to \MechRefNO{}.

\subsection{New variational upper bounds and energy certificates}
\label{sec:record}
\label{sec:certificate}
\label{sec:cost}

\begin{figure}[ht]
\centering
\includegraphics[width=\textwidth]{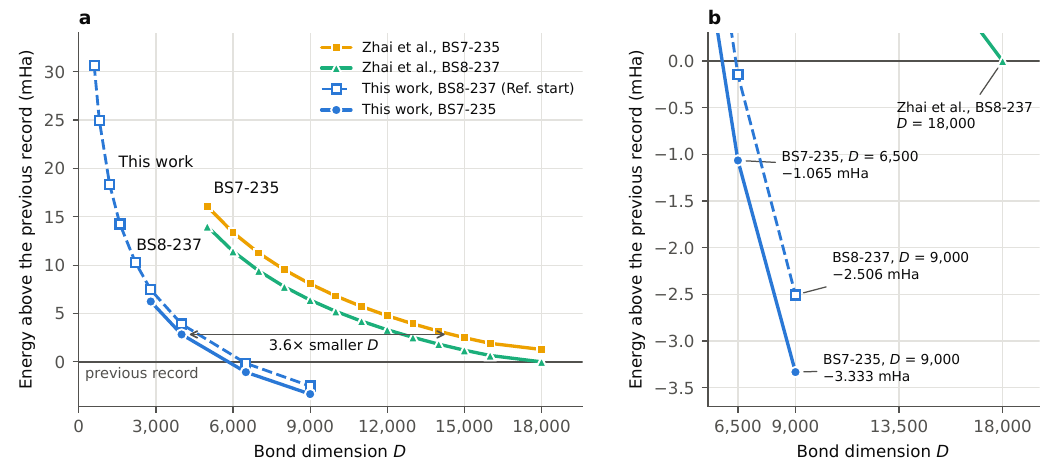}
\caption{Matrix product state energies against bond dimension $D$, plotted relative to the previous
published record (\EPrev~Ha, isomer \PrevIsomer{} at $D=\DPrev$~\cite{zhai2026}). We recomputed our energies
in double precision from stored tensors. The \FlagIsomer{} point at $D=\DFlag$ uses
the version~1 state. \textbf{a}, Our curves in the RC basis (isomer
\PrevIsomer{} from $D=600$ to $D=\DPrevIsoRef$, dashed; isomer \FlagIsomer{} from $D=2{,}800$ to $D=\DFlagNine$, solid)
alongside the two published curves; the arrow joins states of equal energy. \textbf{b}, Close-up below the previous
record, highlighting \FlagIsomer{} at $D=\DFlag$ and $D=\DFlagNine$ and \PrevIsomer{} at $D=\DPrevIsoRef$.}
\label{fig:energy}
\end{figure}

Starting from the agents' state on \FlagIsomer{}, we continued UDMRG in the same orbitals to
$D=\DFlagNine$ on one node with eight H200 GPUs. The double-precision energy of the saved state
was \EFlagNine~Ha (\cref{fig:energy,tab:energies}). This is \MarginPrevNine~\mHa{}
(\KcalMarginPrevNine~kcal/mol) below the published record on \PrevIsomer{} at $D=\DPrev$
and \MarginSameNine~\mHa{} (\KcalMarginSameNine~kcal/mol) below the published value on
\FlagIsomer{} at that bond dimension~\cite{zhai2026}.

The exact ground-state energy remains unknown. Measured against the $D\to\infty$
extrapolation of Zhai et al.~\cite{zhai2026} for \PrevIsomer{} (\EExtrapPrev~Ha), the new
bound reduces the distance from the lowest variational energy by \MarginPrevNine~\mHa{}
(\GapExtrapCutPct\%), from \GapPrevExtrap{} to \GapBestExtrap~\mHa{} (\KcalGapPrevExtrap{} to
\KcalGapBestExtrap~kcal/mol).

\paragraph{From a saved state to an energy certificate.}
A variational energy certificate comprises the state, its orbitals, the conventions and programs
needed to recompute its energy, and the results of numerical checks (\cref{sec:si-certificate}).
We recomputed the energies of our states in \cref{fig:energy,tab:energies} in double precision
from the saved tensors and the original integrals.

Version~1 of our repository~\cite{release} contains the certificate for \FlagIsomer{}
after two sweeps at $D=\DFlag$. Both this calculation and the published $D=\DPrev$ calculation for
\FlagIsomer{} started from the lowest-energy UHF solution found in each search
(\EUHF~Ha in both cases, \cref{sec:si-start}).
In the original RC orbitals the version~1 state has a double-precision energy of
\EFlag~Ha, \MarginPrev~\mHa{} below the previous record. Two more sweeps at the
same $D$ gave \EFlagMoreSweeps~Ha. We continued from the state after sweep~4
to $D=\DFlagNine$, where the energy was \GainNineFlag~\mHa{} below that of the
version~1 state. Version~2~\cite{releasetwo} contains the certificates for both
\FlagIsomer{} and \PrevIsomer{} at $D=\DFlagNine$.

\paragraph{Dependence on the starting determinant.}
On \PrevIsomer{} we used two UHF starting determinants (\cref{sec:si-start,tab:pair}).
From our lowest stable UHF solution (\EUHFPrevOwn~Ha), we obtained
\EPrevIsoOwn~Ha at $D=\DPrevIsoOwn$, \GapPrevIsoOwn~\mHa{} above the record.
The starting UHF energy matches that of the published $D=\DPrev$ calculation. The second determinant was a UHF saddle point
(\EUHFPrevRef~Ha) selected by coupled-cluster energy in Ref.~\cite{zhai2026}. Its UHF energy
was \UHFGapPrevRef~\mHa{} higher, but its coupled-cluster energy was \CCSDGapPrevOwnProgram~\mHa{}
lower. Starting from it lowered the DMRG energy by \PairGapSurvey~\mHa{} at $D=\DSurvey$
and by \PairGapTop~\mHa{} at $D=\DCommonPairTop$.

The second trajectory reached \EPrevIsoRefSixFive~Ha at $D=\DFlag$,
\MarginPrevIsoRefSixFive~\mHa{} below the record. At $D=\DPrevIsoRef$, its double-precision
energy of \EPrevIsoRef~Ha was \MarginPrevIsoRef~\mHa{} (\KcalMarginPrevIsoRef~kcal/mol)
below the record and \MarginSameDPrevIsoRef~\mHa{} (\KcalMarginSameDPrevIsoRef~kcal/mol)
below the published energy for \PrevIsomer{} at the same $D$.

The \FlagIsomer{} and \PrevIsomer{} states differ by \DiffFlagPrevIsoNine~\mHa{} at
$D=\DFlagNine$. At $D=\DFlag$, the version~1 state of \FlagIsomer{} lies
\GapFlagPrevIsoRefSixFive~\mHa{} below the \PrevIsomer{} state on the second trajectory.
Both starting configurations lead to states in the same $(58,55)$
sector. The energy difference alone cannot establish an ordering of the two spin isomers.

\paragraph{Bond dimension and measured cost.}
We also compared the RC energies with the published reverse sweeps, which start from the
large-$D$ calculation (\cref{tab:curve,tab:pair}). On \FlagIsomer{}, matching our $D=\DCampaign$
and $D=4{,}000$ energies required published bond dimensions larger by factors of \EqRatioMin{}
to \EqRatioMax{}. On \PrevIsomer{} the factors were \EqRatioPrevIsoMin{} to \EqRatioPrevIsoMax{}
from the lowest-energy UHF start ($D=2{,}200$ to $\DPrevIsoOwn$) and \EqRatioPrevIsoRefMin{} to
\EqRatioPrevIsoRefMax{} from the coupled-cluster-selected start.

The ratio of the two record bond dimensions gives an estimate of
$\CostPctNine\%$ of the operations per one-way pass under cubic scaling, at an energy
\MarginPrevNine~\mHa{} lower. \Cref{tab:cost} reports the measured times. Our sweep
covers both directions, equivalent to two passes in Ref.~\cite{zhai2026}. Their two passes
at $D=\DPrev$ used \CPUhPrevRecordTwoPasses{} CPU core-hours
(\WallHoursPrevSweep{} hours per pass on \NodesPrevSweep{} nodes of 96 cores),
within \CPUhPrevTotal{} core-hours for the full 50-pass series.

Streaming operators from host memory let us run both $D=\DFlagNine$ calculations on a
single node each (\cref{sec:methods-dmrg}). Two sweeps took \WallHoursNineFlag{} hours
on \FlagIsomer{} and \WallHoursNine{} hours on \PrevIsomer{}. We give the costs of the
earlier steps and of the energy checks in \cref{sec:si-runs}.

\paragraph{Checks of the energies.}
For each $D=\DFlagNine$ state, contractions with two MPO representations agree to all six
reported decimal places. For the $D=\DCampaign$ state, eight sampled local energies agree to
$1.3\times10^{-11}$~Ha with explicit enumeration of all connected determinants
(\cref{sec:si-checks}).

The variational bounds apply to the lowest energy in the $(58,55)$ sector.
The trial states need not be eigenstates of total spin. The values of
$\expect{S^2}$ are \SsqFlagNine{} and \SsqPrevNine{} for the two $D=\DFlagNine$ states and
\SsqReleased{} for the version~1 state. All three lie between \SsqPure{} for an $S=3/2$
eigenstate and \SsqUHF{} for the UHF starting determinant on \FlagIsomer{}
(\cref{sec:si-model,tab:spin}).

\subsection{Testing the basis across all \NIsomers{} starting spin configurations}
\label{sec:isomers}

We next asked whether the same construction works across the broken-symmetry spin configurations
of \femoco{} cataloged by Zhai et al.~\cite{zhai2026}. Each label specifies which three of the
seven iron centers initially carry spin down. All calculations target the same $(58,55)$ sector.
We used \NSurveyRef{} of the published coupled-cluster-selected UHF solutions, recomputed from
their initial guesses, and \NSurveyOwn{} stable minima from our own search (\cref{sec:si-start}).

\begin{figure}[!htp]
\centering
\includegraphics[width=\textwidth]{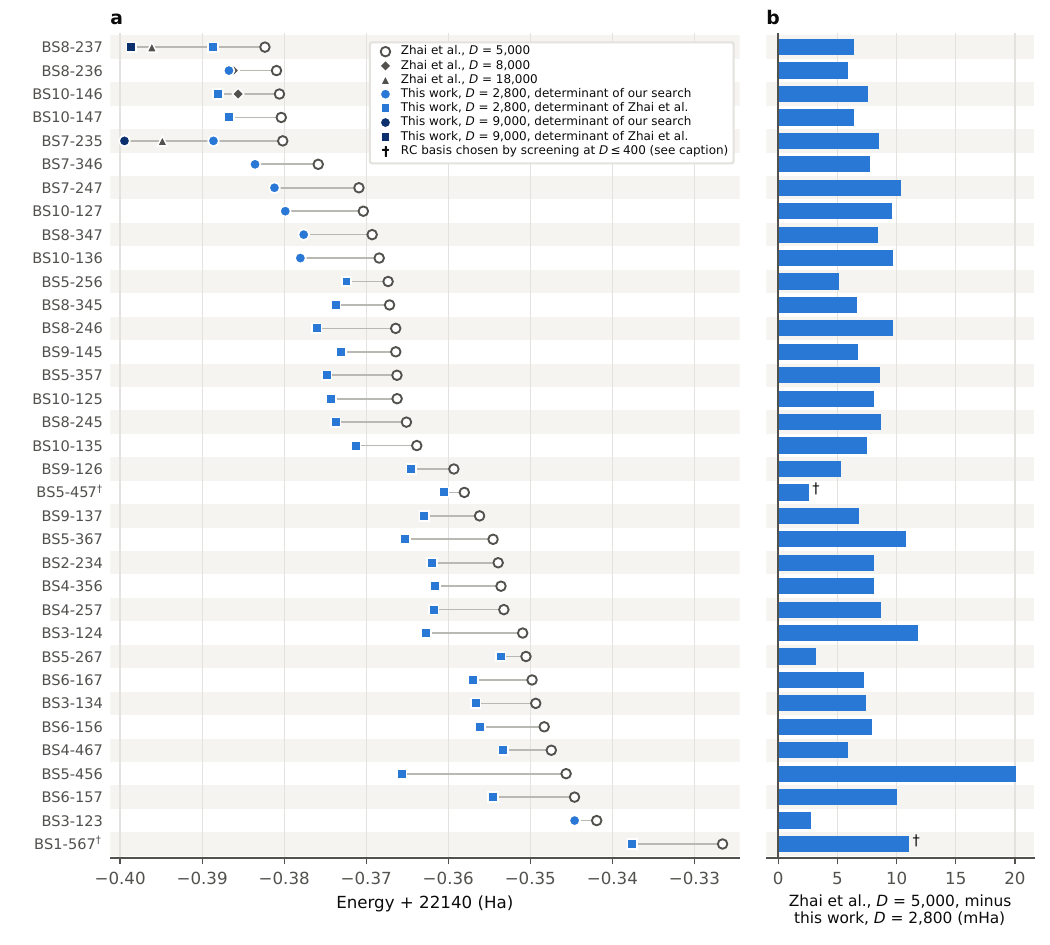}
\caption{DMRG at $D=\DSurvey$ improves on the published $D=5{,}000$ energies for all
\NIsomers{} starting configurations, with additional screening for the two marked by
$\dagger$. Configurations are ordered by their published $D=5{,}000$ energies~\cite{zhai2026}.
\textbf{a}, Energies at these bond dimensions, together with the published $D=8{,}000$
and $D=\DPrev$ values where available and our $D=\DFlagNine$ results for \FlagIsomer{}
and \PrevIsomer{}. Marker shapes for our results indicate the source of the starting
determinant (\cref{sec:si-start}). \textbf{b}, Published energy at $D=5{,}000$ minus
our energy at $D=\DSurvey$. Each positive difference favors RC. For \ScreenedIsomers{},
the standard run prompted additional screening. Only energies at $D\le 400$ entered the
ranking of candidate bases (\cref{sec:si-screening}).}
\label{fig:isomers}
\end{figure}

We compared energies at a common $D=\DSurvey$ with the published $D=5{,}000$ values.
The standard construction, with a natural-orbital reference and one annealing run, gave lower
energies for \NSurveyBelowNO{} of the \NSurvey{} configurations. For the two exceptions,
\ScreenedIsomers{}, the energies were \ScreenedStandardGap~\mHa{} higher, respectively.
We then screened additional RC bases for these two configurations. We used only energies at
$D\le 400$ to rank the candidates (\cref{sec:si-screening}). At $D=\DSurvey$, the selected
bases gave energies \ScreenedGain~\mHa{} below the corresponding benchmarks, bringing the
total to \NSurveyBelow{} of \NSurvey{} (\cref{fig:isomers}).

The ordering of the $D=\DSurvey$ energies has a Spearman correlation of \SurveySpearman{}
with the published ordering at $D=5{,}000$. The three lowest energies, from \PrevIsomer{},
\FlagIsomer{} and BS10-146, span just \SurveyTopThreeSpread~\mHa{}. The survey energies
also improve on the published $D=8{,}000$ results where available. \Cref{tab:isomers}
compares the best energies across bond dimensions for each configuration.

\paragraph{When does the choice of reference matter?}
The standard construction succeeded on all \NUnfrustrated{} geometrically unfrustrated
configurations. In the other \NFrustrated{}, $\mathrm{Fe}_1$ is parallel to at least two of
its three neighbors $\mathrm{Fe}_{2,3,4}$ connected through $\mu_3$ sulfides. These frustrated
configurations include the highest-energy coupled-cluster references in Ref.~\cite{zhai2026}
and both cases that required additional screening.

The two cases differed in what improved the energy. For \ScreenedNOIsomer{}, the screening
retained the natural-orbital reference. Further annealing runs and two additional orbital
relaxations accounted for the improvement. Even with the standard basis, continuing to
$D=\BSFiveADFourK$ lowered the energy to \BSFiveAEFourK~Ha, \BSFiveAMarginFourK~\mHa{}
below the published $D=5{,}000$ value, bringing the total with the standard basis to
\NIsomersBelowNO{} of \NIsomers{} when this larger $D$ is allowed.

For \ScreenedUHFIsomer{} the standard basis still gave an energy \BSOneNODFourKGap~\mHa{}
above the benchmark at $D=4{,}000$. In the $D=400$ pilot state the local spin on
$\mathrm{Fe}_1$, measured as $n_\alpha-n_\beta$ on its five $d$ orbitals, fell from
$+3.71$ to $+2.07$. Four $\alpha$ and four $\beta$ natural orbitals near the Fermi level
had fractional occupations ($0.73$--$0.78$ and $0.23$--$0.29$, respectively).
Restricting the density matrix to the $d$ orbitals of $\mathrm{Fe}_1$ gave ranges of
$0.76$--$0.81$ and $0.26$--$0.35$.
The coupled-cluster iterations starting from the determinant of the most occupied
natural orbitals failed to converge (reported $\Fsix=1.52$).

A warning was already visible at $D=400$. After the final relaxation, the energy was
\BSOneStepTwoRise~\mHa{} higher than in the intermediate basis built on the UHF reference. Retaining
the UHF reference lowered the $D=400$ energy by \ScreenedUHFOneRunMin{} to
\ScreenedUHFOneRunMax~\mHa{} in individual runs with the remaining steps unchanged, and by
\BSOneGainFourH~\mHa{} in the screened basis. The latter gave \BSOneUHFEarlyE~Ha at
$D=\BSOneUHFEarlyD$, already \BSOneUHFEarlyMargin~\mHa{} below the benchmark, and
\BSOneUHFE~Ha at $D=\BSOneUHFD$, a gain of \BSOneUHFMargin~\mHa{}.

\paragraph{Local spin relaxation.}
For \NSurveyNotLate{} configurations, the energy gains at $D=\DSurvey$ ranged from
\SurveyGainOtherMin{} to \SurveyGainOtherMax~\mHa{} (median \SurveyGainOtherMedian~\mHa).
The other \NLateCrossers{}, all frustrated, crossed below the published values only after
steep energy drops and ended \SurveyGainLateMin{} to \SurveyGainLateMax~\mHa{} below them.
The drop occurred in one step for BS5-456, BS5-256 and BS5-267 and over three consecutive
steps for \LateCrosserThreeSteps{}.

To see how these states changed, we measured $n_\alpha-n_\beta$ on each iron center's five
$d$ orbitals from the one-particle density matrix. We examined the final states of all
\NFrustrated{} frustrated configurations and the states at each bond dimension for
\NFeLadders{} of them, \NFeStates{} states in total
(\cref{sec:si-isomers,tab:fespins,tab:fespins-ladder}).

On BS5-456, the spin of $\mathrm{Fe}_1$ stayed near $\FeSpinBFiveBBefore$ up to $D=1{,}600$,
then fell to $\FeSpinBFiveBAfter$ as the energy dropped by \FeStepBFiveB~\mHa{} at
$D=2{,}200$. It reached $\FeSpinBFiveBFinal$ at $D=\DSurvey$. A calculation on another
machine reproduced the drop (\cref{sec:si-isomers}). On other trajectories the center
that lost spin varied (\cref{tab:fespins-ladder}). In every state the signs of all iron
spins agreed with the initial label.

At $D=\DSurvey$, \NFeSmall{} of the \NFrustrated{} states had one iron spin below
\FeSmallBelow{} in magnitude (\FeSmallMin{} to \FeSmallMax), while every other iron
spin was at least \FeRestMin{} in magnitude. The center was $\mathrm{Fe}_1$ in
\NFeSmallOne{} cases and another iron in \NFeSmallOther{}. Only
\FeFullIsomers{} had no such center.

\paragraph{Survey cost.}
Under cubic scaling the ratio of $D=\DSurvey$ to $D=5{,}000$ gives an estimated
\SurveyCostPct\% of the operations per one-way pass. The measured median end-to-end cost
on eight H200 GPUs was \IsoCostMedian{} GPU-hours across \NIsoCost{} configurations,
including \IsoBasisGPUhMedian{} GPU-hours for basis construction and \IsoWallMedian{} hours
of multi-GPU sweep time. The published survey used a median of \IsoCostPrevMedian{}
CPU core-hours (\IsoWallPrevMedian{} hours over \IsoSweepsPrev{} passes on two 96-core
nodes, \cref{tab:cost}). For \ScreenedIsomers{}, the end-to-end costs were
\ScreenedTotalGPUh{} GPU-hours, respectively. Screening on four H100 GPUs accounted for
\ScreenedSearchGPUh{} GPU-hours (\cref{sec:si-screening}).

\section{Discussion}
\label{sec:discussion}

A DMRG calculation can identify useful orbitals well before its energy converges.
For \femoco{}, the agents constructed a basis using states with $D\le 400$. We kept
those orbitals fixed up to $D=\DFlagNine$, where we obtained our lowest energy.
The pilot calculation need only identify a suitable occupied space. Once that space was
fixed, a single set of coupled-cluster amplitudes let the agents compare thousands
of orbital rotations. $\Fsix$ scores orbitals for a fixed reference, and DMRG energies at small $D$
rank the references themselves: they favored the natural-orbital determinant over the Brueckner
determinant at both bond dimensions tested.

How early can we tell that the reference should change? Of the two configurations
that required further screening, \ScreenedNOIsomer{} benefited from more extensive
optimization with the same reference. On \ScreenedUHFIsomer{}, several natural
occupations were fractional and the coupled-cluster iterations failed to converge.
This was the only configuration for which the final $D=400$ energy exceeded the
energy obtained earlier at the same $D$ with the UHF reference. This comparison costs no
calculation beyond $D=400$ and tells the user when to retain both references for screening.

The \NIsomers{} starting configurations differ in their local spin arrangements but share
one Hamiltonian and one particle-number sector. We expect the RC criterion to apply to a
broad range of electronic structure problems. To score a cut, we need only the amplitudes
of the excitations that cross it. When no single determinant dominates, as in the exact
singlet ground state of a two-iron fragment of \femoco{} (Hartree--Fock weight
\FragSingletWeight{}, \cref{sec:si-controls}), the cut weights could be generalized to a
space of reference states~\cite{sharma2014,li2019pcluster,li2025emo}.

The symmetries imposed in DMRG also constrain the orbital search. Here we conserve
$\Nalpha$ and $\Nbeta$ separately and can rotate and order the two sets of spin orbitals
independently. In standard $SU(2)$ spin-adapted DMRG~\cite{zhai2026}, the two spin
projections at each site share a spatial orbital. Starting from a reference with this
property, one could minimize $\Fsix$ over rotations and permutations that act identically
on both spins and preserve the occupied spaces.

For comparisons of classical and quantum algorithms on the LLDUC
model~\cite{reiher2017,li2019femoco,vonburg2021,lee2023,legeza2026}, the choice of
orbitals affects the cost assigned to the classical calculation. The reduction in
bond dimension at equal energy persisted when we used the same solver for both
bases. In the survey, basis construction took a median of \IsoBasisGPUhMedian{} GPU-hours
out of \IsoCostMedian{} GPU-hours end to end.

Zhai et al.~\cite{zhai2026} estimated the ground-state energy by extrapolating twelve energies
from a reverse schedule after reaching $D=\DPrev$. The same extrapolation shows what the RC
basis saves. First, fitting the same functional form to four energies from each forward RC run
through $D=\DFlagNine$ reproduced the published estimates to within \ExtrapFlagHigher{} and
\ExtrapPrevLower~\mHa{} (\cref{tab:extrapolation}), inside chemical accuracy (1~kcal/mol, or
1.6~\mHa{}). For \PrevIsomer{}, the sweeps behind our fit amount to \ExtrapWorkPct\% of the
operations of the published series (\cref{sec:si-extrapolation}).
Second, Zhai et al.\ estimated that a variational energy within 1~kcal/mol of their extrapolated
value requires $D\sim\DChemAcc$ for \PrevIsomer{}. Our fits place the same threshold at
$D\approx\ExtrapFlagReach$ for \FlagIsomer{} and \ExtrapPrevReach{} for \PrevIsomer{}, roughly
half the bond dimension.

The tighter upper bound leaves two physical questions open. The remaining gap, reduced
from \GapPrevExtrap{} to \GapBestExtrap~\mHa{}, is measured against a published
extrapolation~\cite{zhai2026}. The error relative to the exact ground-state energy is unknown.
It is also unclear whether our two lowest $D=\DFlagNine$ states, separated by only
\DiffFlagPrevIsoNine~\mHa{}, represent distinct spin arrangements, and which of the two
spin isomers has the lower energy. Both calculations
target the same particle-number sector, and local iron spins can change markedly
during optimization. Comparing spin correlations between iron centres could help
distinguish the two states.

Judging the agents by the energy at the end of their search would have missed the
value of the orbitals they found. Reused at $D=\DFlagNine$, their orbitals took the energy from
\GapCampaign~\mHa{} above the published record to \MarginPrevNine~\mHa{} below it. As in
automated mathematical
discovery~\cite{openai2026ns,alpoge2026,openai2026omegaupper,openai2026omega}, the
result can be checked independently of the search. Here the saved wavefunction lets
others recompute the variational upper bound even though the exact energy is unknown.

\section{Methods}
\label{sec:methods}
\label{sec:details}

\subsection{The LLDUC Hamiltonian and variational upper bounds}
\label{sec:model}
\label{sec:methods-model}

We use the spin-free LLDUC Hamiltonian $H$ of \femoco{} with 113 electrons in $K=76$
spatial orbitals. The one- and two-electron integrals $h_{pq}$ and $(pq|rs)$ and the
core energy $E_{\mathrm{core}}$ in \cref{eq:hamiltonian} are from Ref.~\cite{li2019femoco}.
All \NIsomers{} starting configurations lie in the particle-number sector
$(\Nalpha,\Nbeta) = (58,55)$ ($S_z = 3/2$).

Separate orthogonal transformations $(U_\alpha,U_\beta)$
of the $\alpha$ and $\beta$ spin orbitals induce an exact particle-number-conserving unitary transformation on Fock
space that leaves the spectrum of $H$ invariant. By the Rayleigh--Ritz variational principle (\cref{eq:variational}),
the expectation value $E[\psi] = \expect{\psi|H|\psi}/\braket{\psi}{\psi}$ of any explicit nonzero wave function
$\ket{\psi}$ in the target $(\Nalpha,\Nbeta)$ sector is an upper bound on the exact sector ground-state energy
$\Ezero$, whether or not $\ket{\psi}$ is an eigenstate of total spin $S^2$. We represent the transformed Hamiltonian as a matrix
product operator (MPO) without screening any integrals (\cref{sec:si-energy}).

\subsection{Starting determinants and coupled-cluster amplitudes}
\label{sec:methods-start}

In our search for broken-symmetry unrestricted Hartree--Fock (UHF) determinants, we enumerate collinear metal-spin
configurations (\NPatterns{} $S_z = 3/2$ patterns across the seven iron centres and molybdenum in the LLDUC model) and
converge each initial density via level-shifted DIIS followed by trust-region Newton optimization with the exact
orbital Hessian and real/complex stability verification (\cref{sec:si-start}). Every reported calculation tracks the
provenance of its starting determinant (\cref{tab:starts,tab:isomers}).
\texttt{U} denotes the lowest-energy stable UHF minimum from our search.
Its energy (\EUHF~Ha on \FlagIsomer{} and \EUHFPrevOwn~Ha on \PrevIsomer{}) agrees to the precision
shown with the starting UHF energy of the corresponding published $D=\DPrev$ calculation~\cite{zhai2026}.
\texttt{C} denotes the determinant with the lowest coupled-cluster energy among the four lowest
stable UHF minima. \texttt{R} denotes the
coupled-cluster-selected UHF solution of Ref.~\cite{zhai2026}, recomputed directly from their published initial guess in
PySCF without further relaxation (including first-order UHF saddle points such as \EUHFPrevRef~Ha on \PrevIsomer{};
\cref{tab:pair}). We solve the unrestricted CCSD equations by DIIS in semicanonical orbitals.
The construction in \cref{alg:rc} uses the amplitudes $(T_1,T_2)$. Coupled-cluster energies
help select starting determinants but enter none of the variational energies we report.

\subsection{Construction of the RC orbital basis}
\label{sec:rc}

\subsubsection{Setting}
\label{sec:rc-setting}
The matrix product state (MPS) lives on a chain of $K$ sites. Site $k$ holds one spin orbital of each spin,
$\varphi_{k\alpha}$ and $\varphi_{k\beta}$, taken from two separate orthonormal sets (spin-unrestricted orbitals),
and the state conserves $\Nalpha$ and $\Nbeta$. An \emph{orbital basis} is the pair of orthogonal matrices
$(U_\alpha,U_\beta)$ whose columns are these orbitals in chain order; it fixes both the orbitals and their order.

Let $\ket{\rf}$ be a determinant, the \emph{reference}, with occupied spaces $\mathcal O_\sigma$ of dimension
$N_\sigma$ and virtual spaces $\mathcal V_\sigma$. Following the split-orbital organization used in spin-unrestricted
DMRG~\cite{zhai2026}, we consider bases in which every $\varphi_{k\sigma}$ lies wholly in $\mathcal O_\sigma$ or in
$\mathcal V_\sigma$. The sites then fall into occupied and virtual ones for each spin, and $\ket{\rf}$ is an exact
product state of the chain: it costs bond dimension $D = 1$. Within this layout, three choices remain free:
\begin{itemize}
\item the orthogonal rotations inside the four blocks $\mathcal O_\alpha$, $\mathcal V_\alpha$, $\mathcal O_\beta$,
      $\mathcal V_\beta$: \NAngles{} angles for the LLDUC model ($58+18$ orbitals of spin $\alpha$, $55+21$ of spin
      $\beta$);
\item the \emph{site placement and ordering}: which chain sites carry occupied versus virtual orbitals for each spin
      (allowing $\alpha$ and $\beta$ occupations to differ at a given site) and their order along the chain;
\item the reference subspace $\mathcal O_\sigma$ itself, together with any final release of $\mathcal O_\sigma$--$\mathcal V_\sigma$ mixing.
\end{itemize}
Whereas Step~1 (initial split localization~\cite{olivares2015} and mutual-information
ordering~\cite{rissler2006,barcza2011}) and Step~6 (variational
orbital relaxation from fixed-MPS density matrices~\cite{krumnow2016,mate2023,friesecke2024}) adapt established
tensor-network primitives, Steps~2--5 introduce the core elements of the RC construction: anchoring $\ket{\rf}$ to
small-$D$ DMRG natural orbitals, compressing cross-cut coupled-cluster response weights without re-solving the amplitude
equations, and placing spin-unrestricted occupied and virtual sites under the same criterion.

\subsubsection{Cut weights and the response-compression functional}
\label{sec:rc-functional}
\label{sec:rc-relation}
\label{sec:rc-scope}
For a fixed reference $\ket{\rf}$, we expand the normalized CCSD state proportional to
$\exp(T)\ket{\rf}$ to first order in $T=T_1+T_2$. We denote the state by $\ket{\Psi}$ and the
single- and double-excitation amplitudes by $t_i^a$ and $t_{ij}^{ab}$, where $i,j$ ($a,b$) run over the
occupied (virtual) spin orbitals of $\ket{\rf}$. For a cut labeled $b$ (distinct from the virtual orbital index in $t_{ij}^{ab}$),
partition the spin orbitals into left and right sets after site $b$ so that $\ket{\rf} = \ket{\rf_L}\ket{\rf_R}$. Any excitation whose orbitals all lie on one side of cut
$b$ contributes to a correction $\ket{\delta_L}$ or $\ket{\delta_R}$ that can be absorbed into that
half of the product state to first order. The amplitudes that \emph{cross} cut $b$ couple excited configurations $\ket{\mu_L}\ket{\nu_R}$ on opposite sides, giving
\begin{equation}
\ket{\Psi} = \big(\ket{\rf_L} + \ket{\delta_L}\big)\big(\ket{\rf_R} + \ket{\delta_R}\big)
  + \sum_{\mu\nu} \Cmat_{\mu\nu}\,\ket{\mu_L}\ket{\nu_R} + O(T^2).
\label{eq:cut}
\end{equation}
To first order in $T$, the Schmidt singular values of $\ket{\Psi}$ across cut $b$ are therefore $1$ and the singular
values $s_j$ of the cross-cut amplitude matrix $\Cmat$. We index these non-reference values in decreasing
order starting at $j=1$. In this approximation, keeping the leading channel and $D-1$ others discards weight
$\sum_{j\ge D} s_j^2$ (\cref{sec:si-firstorder}). The total first-order response weight across cut $b$ is
\begin{equation}
\Cb \;=\; \lVert \Cmat\rVert_F^2 \;=\; \sum_{\substack{\text{doubles}\\ \text{crossing } b}} \big(t_{ij}^{ab}\big)^2
   \;+\; w_s \sum_{\substack{\text{singles}\\ \text{crossing } b}} \big(t_i^a\big)^2 ,
\label{eq:cutweight}
\end{equation}
with $w_s = 1$, summed over distinct excitations ($i<j$ and $a<b$ for equal spins). Because an excitation crosses cut
$b$ if and only if $b$ lies between the smallest and largest chain indices of its orbitals, accumulating $+t^2$ at the
minimum site index and $-t^2$ at the maximum site index followed by a single cumulative sum evaluates the entire profile
$\{\Cb\}_{b=1}^{K-1}$ simultaneously in time linear in the number of amplitudes.

In this first-order model, $\Cb=\sum_{j\ge 1}s_j^2$ is the discarded weight if only the leading
channel is kept. At larger $D$, we use this total weight as an inexpensive proxy for the
tail $\sum_{j\ge D}s_j^2$. To emphasize the cuts with the largest weights, we minimize
the following smooth approximation to their maximum,
\begin{equation}
\Fp \;=\; \Big(\sum_{b=1}^{K-1} \Cb^{\,p}\Big)^{1/p}, \qquad p = 6 .
\label{eq:criterion}
\end{equation}
Here $p=6$ is used for both rotations and orbital ordering. For a fixed reference,
orthogonal transformations within $\mathcal O_\sigma$ and $\mathcal V_\sigma$ preserve the
coupled-cluster equations. Under the four rotations
$W^o_\sigma=\exp(\kappa^o_\sigma-\kappa^{o\top}_\sigma)$ and
$W^v_\sigma=\exp(\kappa^v_\sigma-\kappa^{v\top}_\sigma)$, the amplitudes transform as tensors
(\cref{sec:si-rcbasis}). Each trial rotation can thus be scored by transforming the amplitudes
computed in semicanonical orbitals, without solving the amplitude equations again. We use
L-BFGS with gradients obtained by automatic differentiation for the \NAngles{} continuous
parameters. The reference remains a product state throughout this optimization.

\subsubsection{Constructing and testing the basis}
\label{sec:rc-construction}

In \cref{alg:rc}, $U$ denotes a pair of orbital matrices in chain order and
$\operatorname{DMRG}_D(U)$ a state optimized in that basis up to bond dimension $D$.
We order the localized orbitals by the mutual information of a $D=100$ state.
For a pilot state $\ket{\psi_{\rm p}}$, let $v_{i\sigma}$ be the eigenvectors of its
spin-$\sigma$ one-particle density matrix in decreasing order of occupation.
The reference $\ket{\rf}$ fills the two spaces $\mathcal O_\sigma$ in Step~2.

\begin{procedure}[!htbp]
\caption{RC basis for $H$ from a UHF determinant $\ket{\rf_0}$.}
\label{alg:rc}
\begin{tabular}{@{}r@{\quad}l@{\quad}l@{}}
1 & Initial chain &
    $L\gets\operatorname{SplitLocalize}(\rf_0)$ \\
  & & $U_0\gets\operatorname{MIOrder}(L,\operatorname{DMRG}_{100}(L))$ \\[2pt]
2 & Reference &
    $U_{\rm HF}\gets\operatorname{Rotate}_{\Fsix}(U_0,\rf_0,\operatorname{CCSD}(\rf_0))$ \\
  & & $\ket{\psi_{\rm p}}\gets\operatorname{DMRG}_{400}(U_{\rm HF})$ \\
  & & $\mathcal O_\sigma\gets\operatorname{span}\{v_{i\sigma}:1\le i\le N_\sigma\},\quad \sigma\in\{\alpha,\beta\}$ \\[2pt]
3 & Amplitudes & $T\gets\operatorname{CCSD}(\rf)$ \\[2pt]
4 & Block rotations & $U\gets\operatorname{Rotate}_{\Fsix}(U_0,\rf,T)$ \\[2pt]
5 & Placement & $U\gets\operatorname{polar}(\operatorname{Anneal}_{\Fsix}(U,\rf,T))$ \\[2pt]
6 & Relaxation & \textbf{for} $D$ \textbf{in} $(200,400)$ \textbf{do} \\
  & & \quad $\ket{\psi}\gets\operatorname{DMRG}_{D}(U)$ \\
  & & \quad $\kappa\gets\operatorname{L\!-\!BFGS}(E_\psi,0),\qquad
          U_\sigma\gets U_\sigma e^{\kappa_\sigma}$ \\
  & & \textbf{return} $U=(U_\alpha,U_\beta)$
\end{tabular}
\end{procedure}

For either reference, $\operatorname{Rotate}_{\Fsix}$ projects the starting orbitals onto the
occupied and virtual spaces, orthonormalizes them and minimizes $\Fsix$ within the four
blocks. The placement search alternates discrete moves with the same minimization.
Step~5 of \cref{alg:rc} takes the polar factor of each spin's orbital matrix after
the search. We omitted this last operation for 33 of the 35 survey bases
(\cref{sec:si-ordering}). Both searches use semicanonical CCSD
amplitudes $T=(T_1,T_2)$. The implementation initializes each search with a separate
CCSD solve and reuses the amplitudes for all trial rotations within that search.

In Step~6, L-BFGS starts at $\kappa=0$ and minimizes the energy $E_\psi(\kappa)$
of \eqref{eq:relax} at fixed MPS tensors. The skew-symmetric matrices $\kappa_\sigma$
now allow occupied and virtual orbitals to mix. The second DMRG calculation starts from
the tensors of the first. \Cref{sec:si-rcbasis} gives the initialization, annealing schedule
and optimization details.

For the discovery calculation on \FlagIsomer{}, the team used an earlier orbital-optimized
$D=400$ state for $\psi_{\rm p}$ (\cref{sec:si-start}). It also compared two annealing
runs by their $D=100$ energies. The standard construction uses one run.

Steps~1--6 require no DMRG calculation beyond $D=400$ and take a median of
\IsoBasisMinutesMedian{} minutes (\IsoBasisGPUhMedian{} GPU-hours) on one H200 GPU.
Noisy sweeps in Step~1 and the stochastic proposals in Step~5 introduce variation.
For the same reference on BS5-457, seven annealing runs differed by up to
\SeedSpreadPlaced~\mHa{} at $D=200$ before Step~6. On BS1-567, six complete constructions
differed by up to \SeedSpreadFull~\mHa{} at $D=400$ (\cref{sec:si-screening}).
The comparison at $D=\DSurvey$ in \cref{sec:si-screening} also changes the pilot state and
the number of runs.

For \ScreenedIsomers{}, the $D=\DSurvey$ result of the standard construction prompted a
search over additional bases (\cref{sec:isomers}). On \ScreenedUHFIsomer{} alone the
energy at the end of Step~6 was higher than in the UHF-reference basis of Step~2 at
$D=400$. We ranked candidates by DMRG energies at $D=200$ and $400$, including
two further relaxations for the lowest candidates (\cref{sec:si-screening}).
The selected basis retained the natural-orbital reference for \ScreenedNOIsomer{} and
used the UHF reference for \ScreenedUHFIsomer{}. All subsequent DMRG sweeps used frozen
orbitals (\cref{sec:si-dmrg}).

Split-localized coupled-cluster natural orbitals with genetic-algorithm~\cite{olivares2015,zhai2026}
or mutual-information ordering~\cite{rissler2006,barcza2011} also keep the reference a product
state. RC uses the same criterion for both rotations and ordering and allows the two spins
to be placed separately. Methods that optimize fermionic modes on correlated tensor-network
states~\cite{krumnow2016,mate2023,friesecke2024,li2025emo} can use entanglement or energy
directly. In the standard RC construction, two-particle density matrices for orbital
optimization are needed only in the two small-$D$ relaxations.

\subsection{DMRG optimization and energy evaluation}
\label{sec:energy-evaluation}

With the orbitals fixed, we optimize the MPS by two-site DMRG, conserving $\Nalpha$
and $\Nbeta$ separately. Each sweep visits every bond in both directions. At each step
we retain up to $D$ Schmidt coefficients across all particle-number sectors.
\Cref{sec:si-dmrg} gives the sweep schedules, arithmetic precision and memory requirements.

We evaluate the Rayleigh quotient of each saved state in double precision, rebuilding
the Hamiltonian from the published integrals and the saved orbitals. For \NCertTwoOps{}
states, repeating the contraction with a different MPO representation reproduced the energy
within \CertTwoOpsMaxDiff~Ha (\cref{sec:si-energy,sec:si-checks}).

\subsection{Agent search and human oversight}
\label{sec:agents}
\label{sec:agents-task}
\label{sec:agents-search}
\label{sec:agents-record}

We gave both teams of four agents the same Hamiltonian, particle numbers and
13 published reference energies~\cite{zhai2026}. Each team had \CampaignHours{}
hours on one node with four H100 GPUs (\CampaignGPUMemGB~GB each) and \CampaignCPUCores{}
CPU cores. This included a \CampaignPauseMinutes-minute quota interruption for the RC team.
We asked for a new method and an upper bound supported by a reproducible mathematical
argument or by a trial state with a one-sided statistical bound on its energy. Tuning
known methods or using a package solver counted only as a baseline. The agents had no web access and wrote their
own solvers. Auxiliary calculations using external packages are identified in
\cref{sec:si-start}.

The RC team had a Claude Fable~5.2 leader and three Claude Opus~5.5 workers
(Anthropic). The other team had four Codex agents running \texttt{gpt-6-astra}
(OpenAI), with Claude Opus~5.5 configured as a stand-in. Both teams consulted
GPT-6~Pro. Each team could ask up to four questions per synchronization cycle.
The RC team asked four questions in total.

The teams had no direct contact, but shared a board of results and received each
other's notes with a four-hour delay. The DMRG run in the final RC basis began
before the teams first exchanged notes. Each consultation with GPT-6~Pro used
a separate session, but the logs cannot rule out indirect communication
between the teams through the model. The organizers intervened once,
allowing workers on both teams to launch jobs directly on idle GPUs.

\paragraph{Use of AI systems after the search.}
The authors designed the larger calculations and the error checks.
We used Claude to help write the programs and Codex to submit and monitor
jobs on H200 GPUs (\cref{tab:stages}). We used Gemini~4 Carbon (Google, via
Antigravity) for writing and programming. For the comparison of orbital bases
with the same DMRG solver (\cref{tab:scaling}), we used it to write the scripts
and submit the five jobs.

Gemini~4 Neon (High) helped revise early drafts of the abstract and introduction.
We also edited the manuscript with Claude and with Codex running \texttt{gpt-6.3-astra}.
The authors reviewed and verified all content and take responsibility for it.

\section*{Data availability}
{\emergencystretch=2em
\href{https://github.com/LlIishang/femoco-rc-upper-bound/releases/tag/v1}{Version~1}
of our public repository~\cite{release} contains the \FlagIsomer{} matrix
product state after two sweeps at $D=\DFlag$ (\StateGB~GB), its SHA-256
digest, the RC orbitals, the state-file specification and an exact five-orbital test
case. The data are available under CC~BY~4.0. The LLDUC integrals are available with
Ref.~\cite{li2019femoco}.\par}

\href{https://github.com/LlIishang/femoco-rc/releases/tag/v2}{Version~2}~\cite{releasetwo}
contains the $D=\DBest$ states of \FlagIsomer{} and \PrevIsomer{}, including the
lowest-energy state reported here, with their SHA-256 digests. It also includes the RC
orbital bases and energy records for the \NIsomers{} starting configurations, under the
same licence. We plan to deposit the archive with a permanent DOI upon publication.

\section*{Code availability}
Version~1~\cite{release} provides Python and PyTorch programs
for constructing RC orbitals, running single- and multi-GPU DMRG through $D=\DFlag$
and recomputing energies in double precision. It also includes a standalone NumPy
reader. The code is available under the Apache License~2.0.

Version~2~\cite{releasetwo} includes the DMRG code that streams
operators from host memory to the GPUs for the $D=\DBest$ calculations, the sweep schedules,
the code for basis screening and polar reorthogonalization,
and the script and input data for the energy extrapolations.

It also provides the \NRefTargets{} UHF solutions we obtained from the initial guesses
published by Zhai et al.~\cite{zhai2026}, together with programs to load and check
these solutions. We used \NSurveyRef{} of them as starting determinants in the survey.
The accompanying guide specifies which inputs and intermediate states are available
for the survey and for the comparisons of orbital bases with the same DMRG solver.
As in version~1, the code is available under the Apache License~2.0 and the data under
CC~BY~4.0.

\section*{Acknowledgements}
Wenlong Mou acknowledges support from the Natural Sciences and Engineering Research Council of
Canada (NSERC) through Discovery Grant RGPIN-2024-05092 and from the University of Toronto
through a Connaught New Researcher Award.

We thank the Digital Research Alliance of Canada and Compute Ontario for computational support.
Part of this work was carried out on TamIA, operated by Mila and Calcul Québec, and on Killarney,
operated by the Vector Institute and SciNet.

\bibliographystyle{unsrtnat}
\bibliography{references}

\clearpage
\appendix
\setcounter{table}{0}\setcounter{figure}{0}\setcounter{equation}{0}
\renewcommand{\thetable}{\Alph{section}.\arabic{table}}
\renewcommand{\thefigure}{\Alph{section}.\arabic{figure}}
\renewcommand{\theequation}{\Alph{section}.\arabic{equation}}
\renewcommand{\theHtable}{\Alph{section}.\arabic{table}}
\renewcommand{\theHfigure}{\Alph{section}.\arabic{figure}}
\renewcommand{\theHequation}{\Alph{section}.\arabic{equation}}

\begin{center}
{\Large\bfseries Appendix}
\end{center}

\section{The model, the saved states and their energies}
\label{sec:si-model}

\subsection{The model}
The LLDUC model~\cite{li2019femoco} is the Hamiltonian
\begin{equation}
H = E_{\mathrm{core}} + \sum_{\sigma}\sum_{pq} h_{pq}\,\cre{p\sigma}\ann{q\sigma}
  + \frac12\sum_{\sigma\tau}\sum_{pqrs} (pq|rs)\,\cre{p\sigma}\cre{r\tau}\ann{s\tau}\ann{q\sigma}
\label{eq:hamiltonian}
\end{equation}
on $K = 76$ spatial orbitals $\chi_p$, an active space of 113 electrons in 76 orbitals, with real integrals $h_{pq}$,
$(pq|rs)$ and the constant $E_{\mathrm{core}}$ of the file published with Ref.~\cite{li2019femoco}. We work in the
sector of $\Nalpha = 58$ and $\Nbeta = 55$ electrons ($S_z = 3/2$) and write $\Ezero$ for the lowest eigenvalue of $H$
in it. For every state $\ket{\psi}\neq0$ of the sector,
\begin{equation}
\Ezero \;\le\; E[\psi] \;=\; \frac{\bra{\psi}H\ket{\psi}}{\braket{\psi}{\psi}} ,
\label{eq:variational}
\end{equation}
so the energy of any explicit state is a variational upper bound. The state need not be an eigenstate of the
total spin for \eqref{eq:variational} to hold: the sector contains the states of every total spin $S\ge 3/2$, and
$\Ezero$ is the lowest eigenvalue among all of them.

The three DMRG states in \cref{tab:spin} have $\expect{S^2}$ from \SsqFlagNine{} to \SsqReleased, between \SsqPure{} for an
eigenstate with $S=3/2$ and \SsqUHF{} for the Hartree--Fock determinant from which the calculation of \FlagIsomer{} starts.
On \FlagIsomer{} the value falls from \SsqReleased{} at $D=\DFlag$ to \SsqFlagNine{} at $D=\DFlagNine$.

\begin{table}[ht]
\centering
\small
\caption{Expectation value of the total spin squared. Stored states: computed in double precision as
$\expect{S_-S_+} + S_z(S_z+1)$, where the operator $S_-S_+$ is written in the spin-unrestricted orbitals of the state
through the overlaps of its $\alpha$ and $\beta$ orbitals and contracted with the state site by site. The same program
reproduces the closed formula for a Hartree--Fock determinant and the value from the full space of the five-orbital
test case (\cref{sec:si-format}). Starting determinants (U, R: \cref{sec:si-start}): from the records of the basis
construction.}
\label{tab:spin}
\begin{tabular}{@{}llrr@{}}
\toprule
Isomer & State & $D$ & $\expect{S^2}$ \\
\midrule
BS7-235 & starting determinant (U) & 1 & $17.880$ \\
 & version~1 state & 6{,}500 & $10.750$ \\
 & lowest state & 9{,}000 & $10.274$ \\
BS8-237 & starting determinant (R) & 1 & $17.895$ \\
 & lowest state & 9{,}000 & $10.705$ \\
\midrule
\multicolumn{3}{@{}l}{Eigenstate of total spin $S=3/2$} & $3.750$ \\
\bottomrule
\end{tabular}

\end{table}

\subsection{Contents of an energy certificate}
\label{sec:si-certificate}
We call a \emph{variational energy certificate} the state together with everything needed to recompute its energy:
\begin{enumerate}
\item \textbf{The state.} The nonzero blocks of the tensors $T_k$ of a matrix product state
      \begin{equation}
      \ket{\psi} = \sum_{s_1\dots s_K} T_1^{s_1} T_2^{s_2}\cdots T_K^{s_K}\,\ket{s_1 s_2\dots s_K},
      \qquad s_k\in\{0,\alpha,\beta,\alpha\beta\},
      \end{equation}
      in double precision, with the particle numbers $(\Nalpha,\Nbeta)$ of every bond sector.
      The \FlagIsomer{} state in version~1~\cite{release} ($D=\DFlag$) contains
      \StoredNumbersM~million numbers and occupies \StateGB~GB.
\item \textbf{The orbitals.} Orthogonal matrices $U_\alpha$, $U_\beta$ and a permutation $\pi$; site $k$ holds the
      spin orbitals $\varphi_{k\sigma} = \sum_p (U_\sigma)_{p\,\pi(k)}\,\chi_p$.
\item \textbf{The conventions.} The basis states are
      $\ket{s_1\dots s_K} = \prod_{k=1}^{K} (\cre{k\alpha})^{n_\alpha(s_k)} (\cre{k\beta})^{n_\beta(s_k)}\ket{\mathrm{vac}}$
      with $k=1$ leftmost; the definition of the file fixes every index and sign, and gives reference numbers
      (one amplitude, block counts, the norm) for testing a reader (\cref{sec:si-format}).
\item \textbf{The evaluation.} Programs that compute $\bra{\psi}H\ket{\psi}$ and $\braket{\psi}{\psi}$ from the
      published integrals (\cref{sec:si-energy}).
\item \textbf{Numerical checks.} The norm, particle numbers and agreement between
      contractions with different switch bonds (\cref{sec:si-checks}).
\end{enumerate}
Since $U_\alpha$ and $U_\beta$ act separately on the two spins, the change of orbitals is a unitary on Fock space
that conserves $\Nalpha$ and $\Nbeta$; the state read in the orbitals $\varphi$ is a state of the sector, and its
energy can be computed with the Hamiltonian written in either set of orbitals.

\subsection{Evaluation of the energy}
\label{sec:si-energy}
With the orbitals of the state, the integrals are
\begin{align}
h^{\sigma}_{kl} &= \sum_{ab} h_{ab}\,(U_\sigma)_{a\,\pi(k)} (U_\sigma)_{b\,\pi(l)}, \\
(kl|mn)^{\sigma\tau} &= \sum_{abcd} (ab|cd)\,(U_\sigma)_{a\,\pi(k)} (U_\sigma)_{b\,\pi(l)} (U_\tau)_{c\,\pi(m)} (U_\tau)_{d\,\pi(n)} .
\end{align}
The evaluation program builds the MPO directly from these transformed integrals, starting
from the published FCIDUMP file. It contracts $\bra{\psi}H\ket{\psi}$ and
$\braket{\psi}{\psi}$ from left to right in double precision, using the stored tensors.
The program shares the Hamiltonian, MPO and contraction modules with the optimizer.
We exclude the energy estimates printed during the optimization sweeps.

We switch from normal to complementary operators at the central bond. For
\NCertTwoOps{} states we repeated the evaluation with the switch one bond farther
along the chain. For the LLDUC model the two switch bonds are 38 and 39.
We used both switch bonds for the two $D=\DFlagNine$ states, the version~1 state at $D=\DFlag$ and
\NSurveyTwoOps{} of the \NSurvey{} survey states. For \SurveyOneOpIsomers{} at
$D=\DSurvey$ we used only bond~38. Moving the switch changes the order of
summation while preserving the Hamiltonian. One evaluation of the version~1 state
takes \CertMinutes~minutes on eight GPUs.

\subsection{Checks}
\label{sec:si-checks}
\paragraph{Reproducibility.}
For these \NCertTwoOps{} states the two energies agree within \CertTwoOpsMaxDiff~Ha. For each $D=\DFlagNine$ state they agree to all six
reported decimal places. For the version~1 state at $D=\DFlag$ the difference is
\SwitchBondDiff~Ha, the norm deviation $|\braket{\psi}{\psi}-1|$ is \NormDev{} and no
tensor entry violates the particle-number constraints. The largest absolute entry of
$U_\sigma^\top U_\sigma-I$ over both spins is approximately $3.1\times10^{-14}$.

\paragraph{The operator.} On random systems of three and four orbitals the dense matrix of the operator equals the
Hamiltonian built directly from the fermionic operators to $5\times10^{-15}$, for every switch bond. For the
$D=\DCampaign$ state, the local energies of eight sampled configurations from the operator agree to
$1.3\times10^{-11}$~Ha with an explicit enumeration of all 1{,}772{,}779 connected determinants.

\paragraph{State and file conventions.}
A standalone NumPy reader~\cite{release} checks the quantum numbers and the norm of
the version~1 state. It verifies that all site tensors after the first are right-orthonormal,
with the orthogonality center at the first site. An exact five-orbital example detects
transposed orbital rotations, inverted permutations, exchanged spin labels and fermionic
sign errors (\cref{sec:si-format}).

\section{Details of the RC basis}
\label{sec:si-rcbasis}

\Cref{tab:luo-rc} compares the construction of the RC basis with that of the
localized unrestricted orbitals (LUO) of Zhai et al.~\cite{zhai2026}.

\begin{table}[ht]
\centering
\small
\caption{Comparison of the localized unrestricted orbitals (LUO) of Ref.~\cite{zhai2026} and the response-compression
(RC) orbital basis across each stage of construction.}
\label{tab:luo-rc}
\begin{tabular}{@{}>{\raggedright\arraybackslash}p{0.23\textwidth}>{\raggedright\arraybackslash}p{0.34\textwidth}>{\raggedright\arraybackslash}p{0.36\textwidth}@{}}
\toprule
 & Ref.~\cite{zhai2026} (LUO) & RC basis (this work) \\
\midrule
Occupied and virtual spaces & natural orbitals of the coupled-cluster (UCCSD) solution of one
unrestricted Hartree--Fock determinant & the most occupied natural orbitals of a DMRG state of small bond dimension ($D=400$) \\
Rotation inside the four blocks & Pipek--Mezey spatial localization &
minimization of the cross-cut weight functional $\Fsix$ (\cref{eq:criterion}) \\
Order along the chain & $\alpha$ and $\beta$ orbitals paired by spatial overlap, then pairs ordered
by a genetic algorithm & simulated annealing of placement and order using $\Fsix$, with no spatial
pairing constraint (\cref{alg:rc,sec:si-screening}) \\
Mixing of occupied and virtual orbitals & none & two orbital relaxations at fixed MPS, at
$D=200$ and $400$ in the standard construction \\
\bottomrule
\end{tabular}
\end{table}

\subsection{The first-order argument}
\label{sec:si-firstorder}
The excitation operators of \cref{sec:rc-functional} are
\begin{equation}
T_1 = \sum_{ia} t_i^a\, \cre{a}\ann{i}, \qquad
T_2 = \frac14 \sum_{ijab} t_{ij}^{ab}\, \cre{a}\cre{b}\ann{j}\ann{i},
\end{equation}
where $i,j$ ($a,b$) index occupied (virtual) spin orbitals of the reference.
To separate orders in the amplitudes, let $\ket{\Psi_\epsilon}$ be the unit vector
proportional to $\exp[\epsilon(T_1+T_2)]\ket{\rf}$, with $T_1,T_2$ fixed and $\epsilon\downarrow0$.
At cut $b$, write $s_j^{(b)}$ for the singular values of $\Cmat$ in decreasing order,
starting at $j=1$. We use real, unscaled amplitudes in $\Cmat$.
We pad spectra with zeros when needed.

\paragraph{One cut.}
In bases with the reference configuration first on each side, the coefficient matrix
of $\ket{\Psi_\epsilon}$ has the form
\begin{equation}
 M_b(\epsilon)=
 \begin{pmatrix}1 & \epsilon\,\delta_R^\top\\
                 \epsilon\,\delta_L & \epsilon\,\Cmat\end{pmatrix}
 +O(\epsilon^2).
 \label{eq:response-block}
\end{equation}
Here $\delta_L$ and $\delta_R$ collect the excitations confined to one side in
\eqref{eq:cut}. Rotate the first basis vector on each side to the normalized vector
proportional to $\ket{\rf_X}+\epsilon\ket{\delta_X}$, $X=L,R$, by a rotation of size
$O(\epsilon)$. This eliminates the off-diagonal blocks to first order and changes the
lower-right block by $O(\epsilon^2)$. Singular values change by at most the operator
norm of the remainder. Thus the Schmidt coefficients, indexed from zero, satisfy
\begin{equation}
 \sigma_{b,0}=1+O(\epsilon^2),\qquad
 \sigma_{b,j}=\epsilon s_j^{(b)}+O(\epsilon^2)\quad(j\ge1).
 \label{eq:response-values}
\end{equation}
For fixed chain length $K$ and $D\ge1$, the discarded weight after keeping the
largest $D$ Schmidt coefficients is therefore
\begin{equation}
 \tau_b(D,\epsilon)=\sum_{j\ge D}\sigma_{b,j}^2
   =\epsilon^2\sum_{j\ge D}(s_j^{(b)})^2+O(\epsilon^3).
 \label{eq:response-tail}
\end{equation}

\paragraph{The whole chain.}
Let $\mathcal M_D$ be the set of open-boundary MPS in the same $(\Nalpha,\Nbeta)$
sector as $\ket{\Psi_\epsilon}$, with all bond dimensions at most $D$.
We impose no normalization constraint on the approximating MPS.
The best squared error in the Hilbert space norm satisfies
\begin{equation}
 \max_{1\le b<K}\tau_b(D,\epsilon)
 \ \le\ \inf_{\ket{\phi}\in\mathcal M_D}
     \big\lVert\ket{\Psi_\epsilon}-\ket{\phi}\big\rVert^2
 \ \le\ \sum_{b=1}^{K-1}\tau_b(D,\epsilon).
 \label{eq:chain-tails}
\end{equation}
At any cut $b$, the Hilbert space norm of a state equals the Frobenius norm of its
coefficient matrix. Every MPS in $\mathcal M_D$ gives a matrix of rank at most $D$.
By the singular value decomposition, its squared error at this cut is at least
$\tau_b(D,\epsilon)$. Taking the maximum over cuts proves the lower bound.

For the upper bound, truncate successive singular value decompositions from left
to right as in the tensor-train algorithm (TT-SVD) of Oseledets~\cite[Theorem~2.2]{oseledets2011}.
At cut $b$ the matrix to be truncated is $Q_b^\top M_b$, where
the columns of $Q_b$ are orthonormal and span the retained left space extended by
the next site ($Q_1=I$). Applying $Q_b^\top$ to a best approximation to $M_b$ of rank at most $D$ gives a
candidate of rank at most $D$ with squared error at most $\tau_b$.
Indeed, left multiplication by $Q_b^\top$ cannot increase the Frobenius norm.
The truncated SVD does at least as well as this candidate.
The discarded component at each step is orthogonal to the retained space in which
all later steps act. Choosing singular vectors within particle-number blocks and
retaining up to $D$ of the largest singular values across blocks preserves the sector.
The squared errors therefore add to at most the right-hand side of
\eqref{eq:chain-tails}.

\paragraph{Relation to the RC criterion.}
The bounds in \eqref{eq:chain-tails} use the exact Schmidt tails. Substituting
\eqref{eq:response-tail} gives their leading terms, with an $O(\epsilon^3)$ remainder
in each bound for fixed $K$. At $D=1$, the coefficient of $\epsilon^2$ in
$\tau_b$ is $\Cb$. The corresponding coefficient in the lower bound is
$\max_b\Cb$, which the RC functional in \eqref{eq:criterion} approximates since
\[
 \max_b\Cb \ \le\ \Fsix \ \le\ (K-1)^{1/6}\max_b\Cb .
\]
For $D>1$, the coefficient $\sum_{j\ge D}(s_j^{(b)})^2$ is at most $\Cb$.
Using $\Cb$ in place of this tail to optimize orbital rotations and ordering
at fixed reference is a heuristic, which we test through DMRG energies in
\cref{sec:si-controls}.

\Cref{sec:si-cutmatrix} explains how the particle numbers on either side of a cut
organize the entries of $\Cmat$ into blocks.

\subsection{Rotations inside the blocks and starting orbitals}
With rotations $W^{o}_\sigma = \exp(\kappa^{o}_\sigma - \kappa^{o\top}_\sigma)$ of the occupied orbitals of spin
$\sigma$ and $W^{v}_\sigma$ defined alike for the virtual ones, the amplitudes transform as tensors,
$t_i^a \to \sum_{jb} t_j^b\, (W^o)_{ji} (W^v)_{ba}$ and likewise $t_{ij}^{ab}$ with four factors: the coupled-cluster
equations are unchanged by such rotations, so each trial can reuse the amplitudes for the fixed reference. The functional $\Fp$
in \eqref{eq:criterion} varies smoothly with the angles $\kappa$. Optimizing all \NAngles{} angles for the LLDUC model takes
seconds on one GPU.

The minimization starts from Hartree--Fock orbitals localized on the given orbitals $\chi_p$: for each spin, a
pivoted Cholesky decomposition of the occupied projector picks the $N_\sigma$ orbitals $\chi_p$ that become occupied
sites, the projections onto $\mathcal O_\sigma$ and $\mathcal V_\sigma$ are L\"owdin-orthonormalized, and the sites
are ordered using the mutual information of a noisy $D=100$ DMRG state. We sort the sites
by the Fiedler vector of the mutual-information graph and refine the order by local moves.
This gives the starting chain $U_0$ of \cref{alg:rc}. For a new reference, we project
$U_0$ onto its occupied and virtual spaces and repeat the orthonormalization.

\subsection{Reference determinant}
\label{sec:si-reference}
Rotations within the occupied and virtual spaces preserve the Frobenius norm of
the singles amplitudes $T_1$ for each spin. With the broken-symmetry Hartree--Fock
reference, the two norms are \TOneUHF{}, and one-electron transfers dominate the
middle cuts.
We therefore take as reference the determinant of the $N_\sigma$ most occupied natural orbitals of a DMRG state of
small bond dimension (here $D = 400$), and solve the coupled-cluster equations again for it, in its semicanonical
orbitals. The norms of $T_1$ drop to \TOneNO.
For the RC basis shared by the version~1 state and the $D=\DFlagNine$ state of
\FlagIsomer{}, we computed the $D=400$ pilot state in an orbital-optimized basis.
A pilot state obtained by Step~2 of \cref{alg:rc} gave comparable results
(\cref{sec:si-controls}). On \ScreenedUHFIsomer{} the natural occupations
near the Fermi level were fractional, and the basis selected by screening uses the UHF
reference (\cref{sec:isomers,sec:si-screening}).

\Cref{tab:controls} compares the natural-orbital reference with the Brueckner
determinant and the determinant obtained after a single $T_1$ rotation.

\subsection{Orbital ordering}
\label{sec:si-ordering}
We use simulated annealing to choose which sites carry the occupied and virtual orbitals.
At each of 300 steps we attempt one of three moves between sites at most six positions apart.
We exchange an occupied and a virtual orbital of the same spin (60\%), exchange both
spin orbitals of one site with those of the other (25\%), or exchange two orbitals in
the same block (15\%). We skip invalid moves and reject any move that raises $\Fp$
by more than 3\% before reoptimization.

For each remaining move we reoptimize the rotations for up to 30 L-BFGS iterations
and apply the Metropolis rule to the change in $\Fp$. Let $F_{\rm init}$ be the value
of $\Fp$ after optimizing the rotations for the initial placement. The temperature
decreases geometrically from $0.003 F_{\rm init}$ to $0.0002 F_{\rm init}$.
The search returns the best placement and its optimized rotations.

In \cref{alg:rc}, Step~5 ends by taking the polar factor of each spin's orbital matrix
to restore orthogonality in double precision. In the survey we reorthogonalized only
the two screened bases (\ScreenedIsomers{}).

\subsection{Orbital optimization at fixed MPS}
Let $H$ be written in the current orbitals $U_\sigma$. For a normalized MPS
$\ket{\psi}$, we vary the orbitals with the tensors held fixed. Write $W_\sigma=e^{\kappa_\sigma}$
for the rotations and $\hat\kappa$ for the corresponding generator on Fock space. The energy is
\begin{equation}
E_\psi(\kappa) = \bra{\psi} e^{-\hat\kappa} H e^{\hat\kappa} \ket{\psi}
 = E_{\mathrm{core}} + \sum_\sigma \operatorname{tr}\!\big[h(W_\sigma)\,\gamma^\sigma\big]
 + \frac12 \sum_{\sigma\tau}\sum_{pqrs} (pq|rs)(W_\sigma,W_\tau)\,\Gamma^{\sigma\tau}_{pqrs},
\label{eq:relax}
\end{equation}
where $\gamma$ and $\Gamma$ are the one- and two-particle density matrices of $\ket{\psi}$
and the integrals are evaluated in the new orbitals $U_\sigma W_\sigma$. We use L-BFGS
to minimize this energy over all $K(K-1)/2$ angles of each spin, including rotations
between occupied and virtual orbitals. We first optimize the
orbitals of a $D=200$ state (gain \RelaxGainFirst~\mHa), optimize the state again in the new basis up to $D=400$,
and optimize the orbitals once more (\RelaxGainSecond~\mHa). A third round at $D=800$ gains only \RelaxGainThird~\mHa{} and is not included in the basis.

The result of these steps is the RC basis. The DMRG then runs in it without further changes of the orbitals.

\subsection{Screening of candidate bases for two isomers}
\label{sec:si-screening}
The steps above leave three choices open: the reference determinant, the annealing run of the orbital ordering, and the
number of orbital optimizations at fixed MPS. For the isomers of the survey (\cref{sec:isomers}) they are fixed in
advance---the natural-orbital reference, one annealing run, two orbital optimizations (the \emph{single-seed
construction})---except for \ScreenedIsomers{}. For these two isomers the basis of the single-seed construction left the
certified energy at $D=\DSurvey$ \ScreenedStandardGap~\mHa{} above the published $D=5{,}000$ energy (at
$D=\ScreenedStandardTopD$, \ScreenedStandardTopDiff~\mHa{} relative to it), and the three choices
were made by the variational energy at small bond dimension instead:
\begin{enumerate}[leftmargin=2em,itemsep=2pt,topsep=3pt]
\item candidate bases from further annealing runs, with either reference determinant, are compared by the energy of a
      $D=200$ DMRG state computed from the product state;
\item the lowest candidates are completed by the two orbital optimizations at fixed MPS and compared at $D=400$;
\item the lowest of these are optimized for two further rounds ($D=400$ DMRG, then orbital optimization at fixed MPS),
      and the basis of lowest $D=400$ energy is used.
\end{enumerate}
Every candidate is an RC basis: the functional, the rotations inside the blocks, the annealing moves and the orbital
optimization at fixed MPS are those of the preceding subsections, run by the same programs.

For \ScreenedNOIsomer{}, eleven annealing runs were compared: six with the reference of the single-seed construction, three
with the natural orbitals of the $D=400$ state of the single-seed basis as reference, and two with the Hartree--Fock
reference. The last two lie \ScreenedNOUHFAbove~\mHa{} above the single-seed basis at $D=200$, and the natural-orbital
reference stays. The three lowest runs were completed; at $D=400$ they lie \ScreenedNOOneRunMin{} to
\ScreenedNOOneRunMax~\mHa{} below the single-seed basis, and the lowest of them lies \ScreenedNOOverPilot~\mHa{} below it
after the two further rounds (the single-seed basis itself gains \ScreenedNOControl~\mHa{} from the same two rounds).
For \ScreenedUHFIsomer{}, the $D=400$ pilot state has fractionally occupied $d$ natural orbitals
on $\mathrm{Fe}_1$. The single-seed basis lies
\BSOneStepTwoRise~\mHa{} above its own intermediate basis of Step~2 at $D=400$ (\cref{sec:isomers}). Six annealing runs
with the Hartree--Fock reference were compared and all were completed; at $D=400$ they lie \ScreenedUHFOneRunMin{} to
\ScreenedUHFOneRunMax~\mHa{} below the single-seed basis, and the lowest lies \BSOneGainFourH~\mHa{} below it after
the two further rounds, which the two lowest received.

At $D=\DSurvey$ the certified energies in the bases so chosen lie \ScreenedOverSurvey~\mHa{} below those in the
single-seed bases, from the same starting determinants, and \ScreenedGain~\mHa{} below the published $D=5{,}000$ energies.
The ladders are those of the other isomers, with a third sweep at $D=2{,}200$ for \ScreenedNOIsomer{}.

The results at $D=\DSurvey$ determined which two isomers to screen. Only energies at
$D\le 400$ entered the ranking of candidate bases. Screening took \ScreenedSearchGPUh{}~GPU-hours on four H100 GPUs,
\ScreenedShare{} of the GPU-hours of the ladders to $D=\DSurvey$ with their certificates (\ScreenedLadderGPUh); with the
single-seed construction included, the two isomers took \ScreenedTotalGPUh{}~GPU-hours end to end.
As a separate test, continuing \ScreenedNOIsomer{} in the standard basis from
\BSFiveADSurveyGap~\mHa{} above the published $D=5{,}000$ energy at $D=\DSurvey$
to $D=\BSFiveADFourK$ took \BSFiveAGPUh{} GPU-hours end to end on eight H100 GPUs.

For comparison, on \FlagIsomer{} the standard RC construction gave an energy
\ReproGap~\mHa{} above the agents' result at $D=\DSurvey$. The two constructions
differed in the $D=400$ state used to choose the reference and in the number of
annealing runs (\cref{sec:rc-construction}).

\section{DMRG calculations}
\label{sec:si-dmrg}

\subsection{State, operator and optimization}
Sites are spatial orbitals with the four local states $\ket{0}$, $\ket{\alpha}$, $\ket{\beta}$, $\ket{\alpha\beta}$.
The calculation is a spin-unrestricted DMRG (UDMRG): the tensors are block-sparse in the two particle numbers
$(\Nalpha,\Nbeta)$, and the total spin is not imposed. The Hamiltonian is written in the unrestricted orbitals of
the state, with spin-dependent integrals (\cref{sec:si-energy}), as an exact matrix product operator: normal
operators to the left of a switch bond, complementary operators to its right, and no screening of integrals.

At each step of two-site DMRG we solve the effective eigenproblem by Davidson
iteration to a prescribed residual tolerance. We then keep up to $D$ of the largest
singular values across all particle-number sectors. One sweep traverses the chain
from the first bond to the last and back, taking $2(K-1)$ steps. Zhai et al.~\cite{zhai2026}
count each one-way pass as a sweep, so one sweep of ours corresponds to two of theirs.

In the standard calculation we start from the $D=400$ state of the basis construction
and increase $D$ according to \cref{tab:schedule}. We continued the calculations for
\FlagIsomer{} and \PrevIsomer{} for two sweeps
at $D=\DFlagNine$ with zero noise and a Davidson tolerance of $10^{-4}$.

\begin{table}[ht]
\centering
\caption{Standard schedule through $D=\DFlag$. The noise column gives the perturbation
amplitude for the first and subsequent sweeps at each $D$. We ran one extra sweep at
$D=2{,}200$ for the screened basis of \ScreenedNOIsomer{} and two extra sweeps at
$D=\DFlag$ for \FlagIsomer{} before increasing $D$ to $\DFlagNine$.}
\label{tab:schedule}
\begin{tabular}{@{}rrll@{}}
\toprule
$D$ & Sweeps & Noise & Davidson tolerance \\
\midrule
600 & 2 & $10^{-5}$, then 0 & $2\times10^{-4}$ \\
800 & 3 & $10^{-5}$, then 0 & $2\times10^{-4}$ \\
1{,}200 & 3 & $10^{-5}$, then 0 & $2\times10^{-4}$ \\
1{,}600 & 3 & 0 & $2\times10^{-4}$ \\
2{,}200 & 2 & 0 & $2\times10^{-4}$ \\
2{,}800 & 4 & 0 & $10^{-4}$ \\
4{,}000 & 3 & 0 & $10^{-4}$ \\
6{,}500 & 2 & 0 & $10^{-4}$ \\
\bottomrule
\end{tabular}
\end{table}

\subsection{Parallel implementation and numerical precision}
\label{sec:methods-dmrg}

\paragraph{Distribution across GPUs.}
In the discovery run at $D=\DCampaign$, one process managed four GPUs.
The solver for the continuation and the isomer survey uses one process per GPU.
Each process holds a disjoint subset of MPO
indices, constructs the corresponding enlarged operators and applies its part of
the effective Hamiltonian in each Davidson iteration. Only one operator of each
Hermitian conjugate pair is stored. The process of rank~0 updates the eigensolver.

\paragraph{Host-memory streaming.}
The enlarged operators fit in GPU memory through $D=\DFlag$. At $D=\DFlagNine$,
\texttt{dmrg\_large9.py} keeps up to $115$~GB of operators on each GPU and streams
the rest from page-locked host memory. Transfers overlap with contractions during
each Davidson matrix--vector product. We store inactive environments in host memory
or on local NVMe drives.

\paragraph{Precision.} Environments and enlarged operators are stored in single precision. In the discovery run up to
$D = 2{,}800$ on \FlagIsomer{} they were also multiplied in single precision; from $D = 4{,}000$ on---and at every bond
dimension in the isomer survey (\texttt{--op\_store32})---every enlargement product and
Davidson matvec sum is performed in double precision. We evaluate all saved states in double precision (\cref{sec:si-energy}).

\paragraph{Hardware and cost.}
The discovery run through $D=\DCampaign$ used one node with four H100 GPUs
(\CampaignGPUMemGB~GB each). Each continuation used one node with eight H200 GPUs
(141~GB each) and 1.8~TiB of host RAM. Peak GPU memory allocation was 110.3~GB
per device for \FlagIsomer{} at $D=\DFlag$ and $111$--$112$~GB for \PrevIsomer{}
at $D=\DFlagNine$. The latter calculation used up to \HostMemPeakTB~TB of host
memory in the container.

Each survey run used one node with eight H200 GPUs except for \ScreenedIsomers{}.
For these two isomers we used eight H100 GPUs (80~GB each) for the standard
construction and its DMRG sweeps, and four H100 GPUs for screening and the sweeps
in the selected bases (\cref{sec:si-screening}). \Cref{tab:cost} separates the cost
of the sweeps from that of the energy evaluations.

\begin{table}[!htbp]
\centering
\footnotesize\setlength{\tabcolsep}{3.8pt}
\caption{Cost of the calculations. For \PrevIsomer{}, Zhai et al.~\cite{zhai2026}
report costs on 96-core nodes at $D=\DPrev$, at the two values bracketing $D=\DFlag$,
and for the full 50-pass series. Hours and operations refer to one sweep, a one-way pass
in Ref.~\cite{zhai2026} and a round trip here. We computed GPU-hours from the
elapsed time of each stage and the number of GPUs. The team estimated the cost of
the discovery run. The FP64 total
through $D=\DFlag$ covers the checks on \FlagIsomer{} at $D=\DCampaign$, $4{,}000$
and after each pair of sweeps at $\DFlag$. The range at $D=\DFlagNine$ gives the
cost of checking both switch bonds per isomer.
\textsuperscript{d}Medians for one spin isomer in the survey (\cref{sec:isomers}): up to $D=5{,}000$
across \IsoSweepsPrev{} passes in Ref.~\cite{zhai2026}, and from the starting determinant through basis construction
(\IsoBasisGPUhMedian{}~GPU-h), ladder sweeps (\IsoWallMedian{}~h wall time), and FP64 certificates up to $D=\DSurvey$
across \NIsoCost{} isomers in this work.}
\label{tab:cost}
\begin{tabular}{@{}llrrrrr@{}}
\toprule
 & & & & \multicolumn{2}{c}{One sweep} & \\
\cmidrule(lr){5-6}
Calculation & Hardware & $D$ & Sweeps & Hours & Operations & Total \\
\midrule
Ref.~\cite{zhai2026}, BS8-237 & 24 $\times$ 96 cores & 18{,}000 & 2 & 137.8 & \ensuremath{5.0\times10^{18}} & 634{,}880 core-h \\
 & 12 $\times$ 96 cores & 7{,}000 & 4 & 8.2 & \ensuremath{2.3\times10^{17}} & 37{,}652 core-h \\
 & 12 $\times$ 96 cores & 6{,}000 & 4 & 5.3 & \ensuremath{1.5\times10^{17}} & 24{,}408 core-h \\
\quad whole series & up to 24 $\times$ 96 cores & 5{,}000--18{,}000 & 50 & & & 2{,}768{,}994 core-h \\
\quad another isomer\textsuperscript{d} & 2 $\times$ 96 cores & 5{,}000 & 8 & 13.5 & & 30{,}300 core-h \\
\midrule
This work, BS8-237 & 8 H200 & 9{,}000 & 2 & 3.9--4.2 & --- & 66.0 GPU-h \\
This work, BS7-235 & 8 H200 & 9{,}000 & 2 & 3.8--4.1 & --- & 64.9 GPU-h \\
\quad additional sweeps & 8 H200 & 6{,}500 & 2 & 1.6 & --- & 27.1 GPU-h \\
\quad first two sweeps & 8 H200 & 6{,}500 & 2 & 1.5--1.7 & --- & 26.1 GPU-h \\
 & 8 H200 & 4{,}000 & 3 & 0.5 & --- & 12.1 GPU-h \\
\quad the agents' run & 4 H100 & 400--2{,}800 & & & & $\approx$50 GPU-h \\
\quad FP64 evaluations & 8 H200 & $\le 6{,}500$ & & & & 4.6 GPU-h \\
\quad FP64 evaluations & 8 H200 & 9{,}000 & & & & 5.3--5.5 GPU-h \\
\quad another isomer\textsuperscript{d} & 8 H200 & 2{,}800 & 4 & 0.24 & --- & 21 GPU-h \\
\bottomrule
\end{tabular}

\end{table}

\subsection{Bond dimension at equal energy}
\Cref{tab:energies} gives the energies and discarded weights underlying \cref{fig:energy}.

\begin{table}[!htbp]
\centering
\small\setlength{\tabcolsep}{4.3pt}
\caption{Energies $E$ of matrix product states of the LLDUC model against the bond dimension $D$, in Hartree and
shifted by $22140$~Hartree, with the largest discarded weight $w$. Left and middle: spin-unrestricted DMRG of
Ref.~\cite{zhai2026} for spin isomers \PrevIsomer{} and \FlagIsomer{} (\PrevIsomerLetter{} and \FlagIsomerLetter{} in
their tables); $D=\DPrev$ from their forward schedule, the others from their reverse schedule. Our columns on the right give double-precision
energies recomputed from saved states for \PrevIsomer{} and \FlagIsomer{}.
\textsuperscript{r}\startrefnote.
\textsuperscript{a}Extrapolated energies of Ref.~\cite{zhai2026}: estimates, not bounds.
\textsuperscript{b}After two more sweeps from the version~1 state of \FlagIsomer{} at $D=\DFlag$.}
\label{tab:energies}
\begin{tabular}{@{}rrr@{\hspace{1.5em}}rrr@{\hspace{1.5em}}rrr@{}}
\toprule
\multicolumn{3}{c}{Ref.~\cite{zhai2026}, BS8-237} & \multicolumn{3}{c}{Ref.~\cite{zhai2026}, BS7-235} & \multicolumn{3}{c}{This work, BS8-237\textsuperscript{r}} \\
\cmidrule(r{1.5em}){1-3}\cmidrule(r{1.5em}){4-6}\cmidrule{7-9}
$D$ & $10^{4}w$ & $E$ & $D$ & $10^{4}w$ & $E$ & $D$ & $10^{4}w$ & $E$ \\
\midrule
5{,}000 & $1.08$ & $-0.382131$ & 5{,}000 & $1.40$ & $-0.380060$ & 600 & $2.34$ & $-0.365465$ \\
6{,}000 & $0.94$ & $-0.384697$ & 6{,}000 & $1.20$ & $-0.382754$ & 800 & $2.07$ & $-0.371148$ \\
7{,}000 & $0.83$ & $-0.386720$ & 7{,}000 & $1.11$ & $-0.384879$ & 1{,}200 & $1.71$ & $-0.377775$ \\
8{,}000 & $0.74$ & $-0.388369$ & 8{,}000 & $1.07$ & $-0.386616$ & 1{,}600 & $1.48$ & $-0.381881$ \\
9{,}000 & $0.67$ & $-0.389741$ & 9{,}000 & $1.04$ & $-0.388070$ & 2{,}200 & $1.19$ & $-0.385830$ \\
10{,}000 & $0.64$ & $-0.390912$ & 10{,}000 & $1.01$ & $-0.389322$ & 2{,}800 & $1.12$ & $-0.388683$ \\
11{,}000 & $0.62$ & $-0.391926$ & 11{,}000 & $0.98$ & $-0.390407$ & 4{,}000 & $0.95$ & $-0.392226$ \\
12{,}000 & $0.60$ & $-0.392814$ & 12{,}000 & $0.96$ & $-0.391360$ & 6{,}500 & $0.74$ & $-0.396280$ \\
13{,}000 & $0.59$ & $-0.393599$ & 13{,}000 & $0.94$ & $-0.392205$ & 9{,}000 & $0.66$ & $-0.398639$ \\
14{,}000 & $0.57$ & $-0.394302$ & 14{,}000 & $0.92$ & $-0.392959$ & \multicolumn{3}{c}{\emph{This work, BS7-235}} \\
15{,}000 & $0.55$ & $-0.394930$ & 15{,}000 & $0.89$ & $-0.393634$ & 2{,}800 & $1.16$ & $-0.389890$ \\
16{,}000 & $0.52$ & $-0.395472$ & 16{,}000 & $0.85$ & $-0.394216$ & 4{,}000 & $1.00$ & $-0.393296$ \\
18{,}000 & $0.41$ & $-0.396133$ & 18{,}000 & $0.71$ & $-0.394853$ & 6{,}500 & $0.78$ & $-0.397198$ \\
 &  &  &  &  &  & 6{,}500\textsuperscript{b} & $0.82$ & $-0.397253$ \\
 &  &  &  &  &  & 9{,}000 & $0.69$ & $-0.399466$ \\
\midrule
\multicolumn{2}{@{}l}{extrapolated\textsuperscript{a}} & $-0.410097$ & \multicolumn{2}{l}{extrapolated\textsuperscript{a}} & $-0.410973$ & & & \\
\bottomrule
\end{tabular}

\end{table}

\Cref{tab:curve} compares \FlagIsomer{} and the coupled-cluster-selected start of \PrevIsomer{}
with the corresponding published reverse schedules. For the other start of \PrevIsomer{} we use
the U column of \cref{tab:pair} and the same interpolation in $\log D$ against the published
curve in \cref{tab:energies}. We report a ratio only where the published curve brackets our energy.

\begin{table}[!htbp]
\centering
\small
\caption{FP64-certified energies in the RC basis and the bond dimension at which the published curve of the same spin
isomer~\cite{zhai2026} reaches the same energy (linear interpolation in $\log D$).
For \FlagIsomer{} at $D=\DFlag$ we use the version~1 state.
\textsuperscript{r}\startrefnote.}
\label{tab:curve}
\begin{tabular}{@{}llrrr@{}}
\toprule
Isomer & $D$ & Energy (Ha) & Published $D$ at equal energy & Ratio \\
\midrule
BS7-235 & 2{,}800 & $-22140.389890$ & 10{,}510 & $3.8$ \\
 & 4{,}000 & $-22140.393296$ & 14{,}490 & $3.6$ \\
 & 6{,}500 & $-22140.397198$ & \multicolumn{2}{c}{below the published $D=18{,}000$ curve} \\
 & 9{,}000 & $-22140.399466$ & \multicolumn{2}{c}{below the published $D=18{,}000$ curve} \\
\midrule
BS8-237\textsuperscript{r} & 1{,}600 & $-22140.381881$ & \multicolumn{2}{c}{above the $D=5{,}000$ point} \\
 & 2{,}200 & $-22140.385830$ & 6{,}540 & $3.0$ \\
 & 2{,}800 & $-22140.388683$ & 8{,}220 & $2.9$ \\
 & 4{,}000 & $-22140.392226$ & 11{,}330 & $2.8$ \\
 & 6{,}500 & $-22140.396280$ & \multicolumn{2}{c}{below the published $D=18{,}000$ curve} \\
 & 9{,}000 & $-22140.398639$ & \multicolumn{2}{c}{below the published $D=18{,}000$ curve} \\
\bottomrule
\end{tabular}

\end{table}

\subsection{Records of the calculations}
\label{sec:si-runs}
\Cref{tab:runs} lists every sweep on \FlagIsomer{} from $D=\DCampaign$ through
$D=\DFlagNine$. At $D=\DFlag$ we released the state after sweep~2 in version~1
and used the state after sweep~4 to start the $D=\DFlagNine$ calculation. For \PrevIsomer{}
the two sweeps at $D=\DPrevIsoRef$ continued the calculation in \cref{tab:pair}.

Continuing the agents' \FlagIsomer{} calculation to the version~1 state took
\GPUhScaleUp{} GPU-hours including energy checks (\cref{tab:cost}).
At $D=\DFlagNine$, evaluating the energy at both switch bonds took
\GPUhNineFlagCert{} GPU-hours for \FlagIsomer{} and \GPUhNineCert{} for \PrevIsomer{}.

\begin{table}[!ht]
\centering
\small
\caption{Sweep records for \FlagIsomer{} and \PrevIsomer{}. Each row gives the number
of Davidson matrix--vector products, the largest discarded weight $w$ and the wall
time for one sweep. For each saved state we report the double-precision energy $E$
shifted by $22140$~Hartree and the number of switch bonds used to evaluate it
(\cref{sec:si-energy}). At $D=\DCampaign$ these two columns refer to the check
at the start of the continuation. \textsuperscript{r}\startrefnote.}
\label{tab:runs}
\begin{tabular}{@{}llrrrrrrc@{}}
\toprule
Isomer & GPUs & $D$ & Sweep & Products & $10^4 w$ & Minutes & $E$ & MPOs \\
\midrule
BS7-235 & 4 H100 & 2{,}800 & 1 & $1{,}622$ & $0.98$ & $91$ &  &  \\
 &  &  & 2 & $1{,}246$ & $1.11$ & $98$ &  &  \\
 &  &  & 3 & $1{,}509$ & $1.14$ & $106$ &  &  \\
 &  &  & 4 & $1{,}335$ & $1.16$ & $98$ & $-0.389890$ & 1 \\
\addlinespace
 & 8 H200 & 4{,}000 & 1 & $934$ & $0.82$ & $28$ &  &  \\
 &  &  & 2 & $788$ & $0.96$ & $30$ &  &  \\
 &  &  & 3 & $770$ & $1.00$ & $30$ & $-0.393296$ & 1 \\
\addlinespace
 & 8 H200 & 6{,}500 & 1 & $1{,}005$ & $0.62$ & $91$ &  &  \\
 &  &  & 2 & $801$ & $0.78$ & $99$ & $-0.397198$ & 2 \\
 &  &  & 3 & $775$ & $0.81$ & $95$ &  &  \\
 &  &  & 4 & $765$ & $0.82$ & $94$ & $-0.397253$ & 2 \\
\addlinespace
 & 8 H200 & 9{,}000 & 1 & $944$ & $0.60$ & $229$ &  &  \\
 &  &  & 2 & $774$ & $0.69$ & $244$ & $-0.399466$ & 2 \\
\midrule
BS8-237\textsuperscript{r} & 8 H200 & 9{,}000 & 1 & $980$ & $0.57$ & $232$ &  &  \\
 &  &  & 2 & $815$ & $0.66$ & $249$ & $-0.398639$ & 2 \\
\bottomrule
\end{tabular}

\end{table}

\subsection{Extrapolation to infinite bond dimension}
\label{sec:si-extrapolation}

Following Zhai et al.~\cite{zhai2026}, we fitted the energy as a function of $D$,
\[
  E(D) = E_\infty + A\exp\!\bigl[-\kappa(\ln D)^2\bigr], \qquad \kappa>0.
\]
Zhai et al.\ used energies from the reverse schedule at $D=16{,}000,\,15{,}000,\ldots,5{,}000$.
For each RC run we fitted $E_\infty$, $A$ and $\kappa$ by unweighted least squares
at the four largest bond dimensions common to both forward runs
($D=\DCampaign,\,4{,}000,\,\DFlag,\,\DFlagNine$). We used the unrounded energies of
the saved states in \cref{tab:energies}.

For \FlagIsomer{} at $D=\DFlag$, we used the state after sweep~4, which served
as the starting point for $D=\DFlagNine$. For \PrevIsomer{},
we selected the starting determinant by coupled-cluster energy, whereas Zhai et al.\
selected it by UHF energy (\cref{sec:si-start}).

\begin{table}[!htbp]
\centering
\small
\caption{Extrapolated UDMRG energies $E_\infty$ for the LLDUC model. The last column
gives the RC estimate minus the corresponding estimate in Supplementary Table~19 of
Ref.~\cite{zhai2026}. The extrapolations do not provide variational upper bounds.}
\label{tab:extrapolation}
\begin{tabular}{@{}lrrr@{}}
\toprule
Configuration & Ref.~\cite{zhai2026} (Ha) & RC (Ha) & Difference (\mHa) \\
\midrule
BS7-235 & $-22140.410973$ & $-22140.410792$ & $+0.181$ \\
BS8-237 & $-22140.410097$ & $-22140.410980$ & $-0.883$ \\
\bottomrule
\end{tabular}

\end{table}

Each RC fit uses four energies to determine three parameters. For \FlagIsomer{},
using the version~1 state after sweep~2 at $D=\DFlag$ lowers the estimate in \cref{tab:extrapolation}
by \ExtrapFlagShift~\mHa{}. For \PrevIsomer{}, adding the $D=2{,}200$ point raises
the estimate by \ExtrapPrevShift~\mHa{}.

A fitted curve lies $\delta=1$~kcal/mol above its own $E_\infty$ at
$D=\exp\sqrt{\ln(A/\delta)/\kappa}$. This gives $D\approx\ExtrapFlagReach$ for \FlagIsomer{} and
\ExtrapPrevReach{} for \PrevIsomer{}, or \ExtrapFlagReachAlt{} and \ExtrapPrevReachAlt{} with the changes
of input described above. The same formula applied to the published reverse-schedule energies of
\PrevIsomer{} reproduces the $D\sim\DChemAcc$ of Zhai et al.~\cite{zhai2026}.

For \PrevIsomer{}, we estimated the work of each sweep schedule by assigning
a cost proportional to $D^3$ to each one-way pass, with the same proportionality
constant for both solvers. We counted 48 passes in the RC basis from $D=600$ to
$D=\DFlagNine$ (\cref{tab:schedule}). For Zhai et al.\ we counted the 50 passes
in \cref{tab:cost}, two at $D=\DPrev$ and 48 on the reverse schedule.
Counting the DMRG sweeps alone, the sum of $D^3$ over our passes was \ExtrapWorkPct\% of the
corresponding sum for Zhai et al.

\section{Starting determinant, coupled-cluster amplitudes, density matrices and software}
\label{sec:si-start}

\paragraph{Hartree--Fock.} Broken-symmetry unrestricted Hartree--Fock (UHF). A starting density is a spin pattern:
which three of the seven iron centres carry spin down, which three carry one more minority-spin $d$ electron, and
the $d$ occupations of molybdenum; there are \NPatterns{} patterns with $S_z = 3/2$. In our search, level-shifted
iterations with DIIS are followed by a trust-region Newton method with the exact orbital Hessian, and we check each
solution for stability against real and complex rotations.

\paragraph{Origin of the starting determinants.} The UHF solution from which a basis is built has one of three
origins, and every energy of this work is listed with the origin of its starting determinant (\cref{tab:isomers}).
\begin{itemize}
\item \emph{Our search, lowest UHF energy} (U). We select the stable minimum of lowest UHF energy
      over all \NPatterns{} patterns. For \FlagIsomer{}, the calculation that gave the version~1
      state and continued to $D=\DFlagNine$ started from this minimum (\EUHF~Ha).
\item \emph{Our search, lowest coupled-cluster energy} (C). We run coupled cluster with singles and
      doubles (CCSD) for the four stable minima with the lowest UHF energies. Among the candidates
      for which CCSD converges, we select the determinant with the lowest CCSD energy.
\item \emph{Taken from Ref.~\cite{zhai2026}} (R). For each isomer, Zhai et al.\ ran unrestricted
      CCSD for the 24 candidates with the lowest recorded UHF energies. For their $D=5{,}000$
      calculation they chose the determinant with the lowest CCSD energy among the runs that
      had converged at the time of selection. We recomputed the UHF solution with PySCF from
      their published initial guess and used it without further optimization.
      For \RefExceptionIsomer{}, a candidate that had not yet converged later gave a lower
      CCSD energy. Our CCSD energy for the determinant selected originally is
      \RefExceptionGap~\mHa{} above the value in their Supplementary Table~4.
\end{itemize}
For the two calculations at $D=\DPrev$, Zhai et al.~\cite{zhai2026} chose the lowest-energy
UHF solution they found for each isomer. The UHF energies of our type U starts agree with theirs to the
precision shown here, \EUHF~Ha for \FlagIsomer{} and \EUHFPrevOwn~Ha for \PrevIsomer{}.

For \PrevIsomer{}, the type R solution in Supplementary Table~2 of
Ref.~\cite{zhai2026} is a UHF saddle point with one negative eigenvalue of the
orbital Hessian. From the same initial guess, our search for stable minima
converged to a different solution (\EUHFPrevOther~Ha).
\Cref{tab:pair} compares the DMRG energies from starts U and R at each common
bond dimension.

\begin{table}[ht]
\centering
\small
\caption{Isomer \PrevIsomer{} from its two starting determinants: FP64-certified energies $E$ in Hartree, shifted by
$22140$~Hartree, and the largest discarded weight $w$ of the last sweep. U denotes our lowest-energy UHF determinant
(calculated to $D=\DCommonPairTop$). R: \startrefnote{}
(continued to $D=\DPrevIsoRef$). Diff.: R minus U, in \mHa.}
\label{tab:pair}
\begin{tabular}{@{}rrrrrr@{}}
\toprule
 & \multicolumn{2}{c}{Our search (U)} & \multicolumn{2}{c}{Second determinant (R)} & \\
\cmidrule(lr){2-3}\cmidrule(lr){4-5}
$D$ & $10^{4}w$ & $E$ & $10^{4}w$ & $E$ & Diff. \\
\midrule
600 & $3.46$ & $-0.363543$ & $2.34$ & $-0.365465$ & $-1.922$ \\
800 & $3.18$ & $-0.369315$ & $2.07$ & $-0.371148$ & $-1.833$ \\
1{,}200 & $2.57$ & $-0.376247$ & $1.71$ & $-0.377775$ & $-1.528$ \\
1{,}600 & $2.22$ & $-0.380507$ & $1.48$ & $-0.381881$ & $-1.375$ \\
2{,}200 & $1.82$ & $-0.384579$ & $1.19$ & $-0.385830$ & $-1.252$ \\
2{,}800 & $1.69$ & $-0.387528$ & $1.12$ & $-0.388683$ & $-1.156$ \\
4{,}000 & $1.40$ & $-0.391245$ & $0.95$ & $-0.392226$ & $-0.981$ \\
6{,}500 & $1.06$ & $-0.395459$ & $0.74$ & $-0.396280$ & $-0.821$ \\
9{,}000 & --- & --- & $0.66$ & $-0.398639$ & --- \\
\bottomrule
\end{tabular}

\end{table}

The four published $D=8{,}000$ calculations (\DEightKIsomers) continue from the final $D=5{,}000$ states
with the same orbitals and site order~\cite{zhai2026}. For \DEightKLowestUHFIsomers{}, the determinant
selected by CCSD also has the lowest UHF energy. For all four isomers, the UHF energies of our starting
determinants at $D=\DSurvey$ agree with those of the published $D=5{,}000$ runs to eight decimal places in Hartree.

\paragraph{Starting determinants in the survey.}
\Cref{tab:starts} lists the initial UHF determinants for the $D=\DSurvey$ survey, including
start R for \PrevIsomer{} (\cref{tab:pair}). Of the \NSurveyRef{} solutions recomputed from
published guesses, \NSurveyUnstable{} failed the UHF stability test. All \NSurveyOwn{} from our search
passed. The RC construction can later replace the UHF reference with a natural-orbital
determinant (\cref{sec:si-reference}).

\begin{table}[!ht]
\centering
\small
\caption{Starting determinants of the \NIsomers{} isomers in the order of \cref{tab:isomers}.
We give total energies for UHF and CCSD. The last two columns refer to the initial UHF determinant.
U and C denote minima selected by UHF and CCSD energy, respectively.
\textup{R.} \startrefnote{}. A dagger marks RC basis screening from a fixed UHF start (\cref{sec:si-screening}).}
\label{tab:starts}
\begin{tabular}{@{}lcrrrc@{}}
\toprule
Isomer & Start & $E_{\mathrm{UHF}}$ (Ha) & $E_{\mathrm{CCSD}}$ (Ha) & $\expect{S^2}$ & Stable \\
\midrule
BS8-237 (BS8-E) & R & $-22139.981193$ & $-22140.306453$ & $17.89$ & No \\
BS7-235 (BS7-C) & U & $-22139.990392$ & $-22140.305389$ & $17.88$ & Yes \\
BS8-236 (BS8-F) & C & $-22139.983280$ & $-22140.298387$ & $17.96$ & Yes \\
BS10-146 (BS10-B) & R & $-22139.970415$ & $-22140.300672$ & $17.96$ & Yes \\
BS10-147 (BS10-A) & R & $-22139.968006$ & $-22140.298846$ & $17.68$ & No \\
BS7-346 (BS7-A) & C & $-22139.968168$ & $-22140.279271$ & $18.01$ & Yes \\
BS7-247 (BS7-B) & C & $-22139.966265$ & $-22140.275349$ & $18.12$ & Yes \\
BS10-127 (BS10-F) & C & $-22139.972549$ & $-22140.281838$ & $17.73$ & Yes \\
BS8-347 (BS8-B) & C & $-22139.980045$ & $-22140.278984$ & $18.03$ & Yes \\
BS10-136 (BS10-D) & C & $-22139.976220$ & $-22140.282943$ & $17.79$ & Yes \\
BS5-256 (BS5-E) & R & $-22139.957932$ & $-22140.260294$ & $18.04$ & No \\
BS8-345 (BS8-A) & R & $-22139.976289$ & $-22140.279251$ & $17.88$ & Yes \\
BS8-246 (BS8-D) & R & $-22139.978950$ & $-22140.277791$ & $18.03$ & Yes \\
BS9-145 (BS9-A) & R & $-22139.981319$ & $-22140.285676$ & $18.14$ & Yes \\
BS5-357 (BS5-C) & R & $-22139.961694$ & $-22140.257313$ & $17.80$ & Yes \\
BS10-125 (BS10-E) & R & $-22139.972071$ & $-22140.281324$ & $17.98$ & Yes \\
BS8-245 (BS8-C) & R & $-22139.972067$ & $-22140.280005$ & $17.92$ & No \\
BS10-135 (BS10-C) & R & $-22139.959790$ & $-22140.277971$ & $17.82$ & No \\
BS9-126 (BS9-C) & R & $-22139.967236$ & $-22140.271147$ & $18.01$ & Yes \\
BS5-457 (BS5-A) & R\textsuperscript{$\dagger$} & $-22139.946395$ & $-22140.244800$ & $17.83$ & Yes \\
BS9-137 (BS9-B) & R & $-22139.976101$ & $-22140.271003$ & $18.09$ & Yes \\
BS5-367 (BS5-D) & R & $-22139.951294$ & $-22140.258256$ & $18.00$ & No \\
BS2-234 (BS2) & R & $-22139.974079$ & $-22140.281779$ & $17.94$ & Yes \\
BS4-356 (BS4-B) & R & $-22139.963578$ & $-22140.275849$ & $17.91$ & Yes \\
BS4-257 (BS4-C) & R & $-22139.967693$ & $-22140.272218$ & $17.94$ & Yes \\
BS3-124 (BS3-B) & R & $-22139.970362$ & $-22140.275446$ & $18.12$ & Yes \\
BS5-267 (BS5-F) & R & $-22139.955537$ & $-22140.267021$ & $17.81$ & Yes \\
BS6-167 (BS6-C) & R & $-22139.959178$ & $-22140.276379$ & $17.76$ & Yes \\
BS3-134 (BS3-A) & R & $-22139.967909$ & $-22140.275898$ & $17.98$ & No \\
BS6-156 (BS6-B) & R & $-22139.956861$ & $-22140.269801$ & $17.86$ & Yes \\
BS4-467 (BS4-A) & R & $-22139.958529$ & $-22140.274622$ & $17.87$ & Yes \\
BS5-456 (BS5-B) & R & $-22139.946956$ & $-22140.252662$ & $17.99$ & Yes \\
BS6-157 (BS6-A) & R & $-22139.949693$ & $-22140.267123$ & $17.57$ & Yes \\
BS3-123 (BS3-C) & C & $-22139.961257$ & $-22140.265054$ & $18.07$ & Yes \\
BS1-567 (BS1) & R\textsuperscript{$\dagger$} & $-22139.917295$ & $-22140.208181$ & $18.16$ & Yes \\
\bottomrule

\end{tabular}
\end{table}

\paragraph{Coupled cluster.} Spin-orbital coupled cluster with singles and doubles for an unrestricted reference,
by the standard amplitude equations with DIIS. The basis score uses only the amplitudes. Coupled-cluster
energies are used to select starting determinants and give no variational bound.

\paragraph{Density matrices.} The one- and two-particle density matrices of a matrix product state are contracted
from left and right environments of the operator strings, in the Jordan--Wigner representation of the chain.

\paragraph{Software and pilot-state provenance.} All custom programs are written in Python on PyTorch (version 2.15.0)
and NumPy. We used two external chemistry packages for specific auxiliary steps.
For type~R starts, we used PySCF to recompute the UHF solutions from the initial guesses of Ref.~\cite{zhai2026}.
For the discovery state of \FlagIsomer{}, the $D=400$ natural-orbital reference in step~2 of \cref{alg:rc} was extracted
from a trial state computed in an earlier orbital-optimized basis whose initial sweeps and density matrices used
\texttt{block2}.

An end-to-end control using only our own solvers gave an energy
\PackageFreeGain~\mHa{} lower at the same stage before orbital placement at $D=400$
(\cref{sec:si-controls,tab:controls}).
For every RC basis constructed after the discovery run, we used our own solvers for steps~1--6.
The programs of the discovery run were written by its agents, those of the later stages
by the authors with AI assistance (\cref{tab:stages}); the AI systems used are named in \cref{sec:agents-search}.

\section{The matrix of crossing amplitudes}
\label{sec:si-cutmatrix}
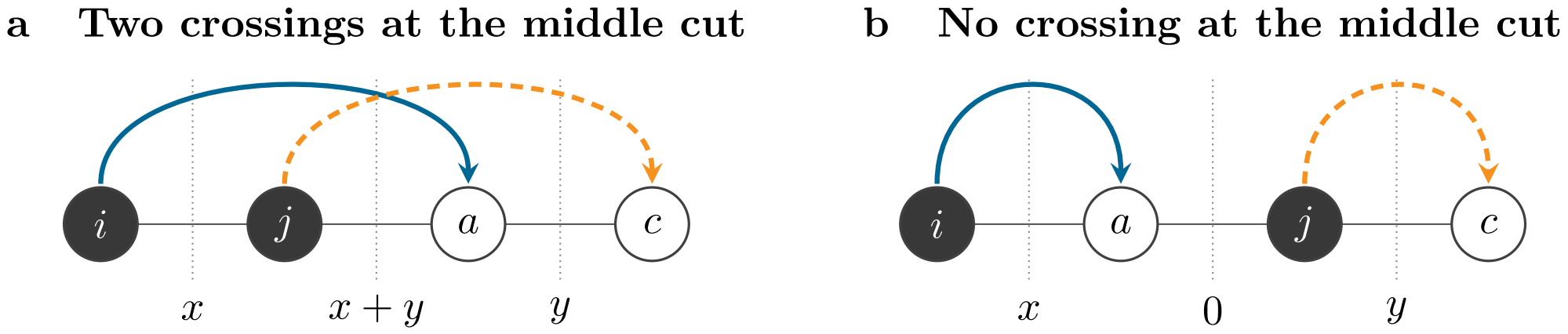
\begin{figure}[htbp]
\centering
\begin{tikzpicture}[
    x=1.55cm,y=1cm,font=\small,
    site/.style={circle,draw=black!75,semithick,minimum size=6.2mm,inner sep=0pt},
    occ/.style={site,fill=black!78,text=white},
    vir/.style={site,fill=white},
    first/.style={->,>=stealth,very thick,MidnightBlue},
    second/.style={->,>=stealth,very thick,BurntOrange,densely dashed}]
  \foreach \shift in {0,4.55}{
    \begin{scope}[shift={(\shift,0)}]
      \draw[thin,black!65] (0,0)--(3,0);
      \foreach \cut in {0.5,1.5,2.5}
        \draw[black!45,densely dotted] (\cut,1.22)--(\cut,-0.48);
      \node[occ] at (0,0) {$i$};
      \node[vir] at (3,0) {$c$};
      \node at (0.5,-0.73) {$x$};
      \node at (2.5,-0.73) {$y$};
    \end{scope}
  }
  \node[font=\small\bfseries] at (1.5,1.67) {a\quad Two crossings at the middle cut};
  \node[occ] at (1,0) {$j$};
  \node[vir] at (2,0) {$a$};
  \draw[first] (0,0.34) .. controls (0,1.44) and (2,1.44) .. (2,0.34);
  \draw[second] (1,0.34) .. controls (1,1.44) and (3,1.44) .. (3,0.34);
  \node at (1.5,-0.73) {$x+y$};
  \begin{scope}[shift={(4.55,0)}]
    \node[font=\small\bfseries] at (1.5,1.67) {b\quad No crossing at the middle cut};
    \node[vir] at (1,0) {$a$};
    \node[occ] at (2,0) {$j$};
    \draw[first] (0,0.34) .. controls (0,1.44) and (1,1.44) .. (1,0.34);
    \draw[second] (2,0.34) .. controls (2,1.44) and (3,1.44) .. (3,0.34);
    \node at (1.5,-0.73) {$0$};
  \end{scope}
\end{tikzpicture}
\caption{How orbital order changes the weight across a cut. For one spin, consider the single
excitations $i\to a$ (solid, squared amplitude $x$) and $j\to c$ (dashed, squared amplitude $y$).
Filled circles denote occupied orbitals and open circles denote virtual orbitals. The quantities
under the dotted lines give the contributions of these two excitations to each cut weight.
Exchanging the two middle sites takes the central contribution from $x+y$ in \textbf{a} to zero
in \textbf{b}, with both amplitudes unchanged. The full score includes all singles and doubles.}
\label{fig:cut-example}
\end{figure}

The rows and columns of $\Cmat$ in \eqref{eq:cut} label the excited configurations
on the left and right of cut $b$, respectively. For example, the excitation $i\to a$
at the middle cut of \cref{fig:cut-example}a pairs a hole on the left with an extra
electron on the right. In \cref{fig:cut-example}b both orbitals are on the left,
so the same amplitude enters $\ket{\delta_L}$ instead. Placing $a$ next to $i$
reduces the number of cuts that the excitation crosses. A double excitation crosses
every cut that separates its four orbitals into two nonempty sets, even when the
net charge transfer is zero.

\paragraph{Particle-number sectors.}
Let $q=(q_\alpha,q_\beta)$ denote the changes in the numbers of $\alpha$ and $\beta$
electrons on the left relative to $\ket{\rf_L}$. A row with change $q$ couples only
to columns with change $-q$. Single and double excitations transfer at most two
electrons across the cut, so the blocks of $\Cmat$ have 13 possible labels,
\begin{equation}
 q\in\{(0,0),\,\pm(1,0),\,\pm(0,1),\,\pm(2,0),\,\pm(0,2),\,
             \pm(1,1),\,\pm(1,-1)\}.
 \label{eq:transfer-sectors}
\end{equation}
Some blocks can be empty at a given cut. In the $(0,0)$ block, each double
excitation creates one spin-preserving particle--hole pair on each side.
The sectors $\pm(1,-1)$ describe two electrons of opposite spin crossing in opposite
directions. The squared Frobenius norms of all the blocks sum to $\Cb$, so the
orbital search can evaluate \eqref{eq:cutweight} without computing singular values.

\paragraph{One-electron transfer.}
In each of the four sectors with $|q_\alpha|+|q_\beta|=1$, the total number of
particle and hole indices on each side is odd. A single excitation has one
index on each side. A double excitation splits its four indices as $1+3$ or $3+1$.
Order the rows with one index before those with three, and reverse this order
for the columns. In the resulting block $M$, the singles occupy $S$ and the
doubles occupy $A$ and $B$. To compute the nonzero singular values of $M$,
we use the square matrix $\widetilde M$ given by
\begin{equation}
 M=\begin{pmatrix} A&S\\0&B\end{pmatrix},
 \qquad
 \widetilde M=\begin{pmatrix}(AA^\top)^{1/2}&S\\0&(B^\top B)^{1/2}\end{pmatrix}.
 \label{eq:cut-gram}
\end{equation}
The lower-left block vanishes because three indices on each side would require
a triple excitation. Both square roots in \eqref{eq:cut-gram} are positive
semidefinite. Replacing $A$ by $(AA^\top)^{1/2}$ gives a matrix $M'$ with $M'M'^\top=MM^\top$. Replacing $B$
in $M'$ by $(B^\top B)^{1/2}$ gives $\widetilde M^\top\widetilde M=M'^\top M'$.
Thus both steps preserve all nonzero singular values and their multiplicities,
even if $A$ or $B$ is rank deficient. The order of $\widetilde M$ is the total
number of one-index configurations on the two sides.

\paragraph{Comparison with DMRG bond spectra.}
We tested the first-order prediction on two saved DMRG states of \FlagIsomer{}.
We set $\epsilon=1$ in the leading terms of \eqref{eq:response-values} and used
$(s_j^{(b)})^2$ to estimate the Schmidt weights relative to the reference weight.
For each cut $b$ and threshold $u$, we counted the values with $(s_j^{(b)})^2>u$.
At the same cut in the DMRG state, we removed one copy of the largest Schmidt weight $w_0$ in
the $(0,0)$ sector and counted all remaining weights $w$ with $w/w_0>u$ across
all sectors. \Cref{tab:response-counts} gives the mean counts over the 37 cuts
$b=20,\ldots,56$.

For the orbital-optimized (OO) basis, we used the initial UHF occupation pattern
to identify the $(0,0)$ sector. The orbital optimization at $D=100$ mixed occupied
and virtual orbitals. For each spin, we projected the optimized orbitals back
onto the corresponding occupied and virtual UHF spaces and used the orthogonal
polar factors of the overlap matrices to rotate the CCSD amplitudes. This gives an approximate match to
the OO basis. For the natural-orbital reference, the prediction and the DMRG state
used the same $\Fsix$-optimized orbitals, before orbital placement and relaxation.

The two states have different bond dimensions, so we compare counts within each
basis. For the natural-orbital reference the first-order prediction follows the DMRG counts
at all three thresholds (\RespNOPred{} against \RespNODMRG{}); for OO it undercounts the
weakest channels, at $u=10^{-4}$.

\begin{table}[!htbp]
\centering
\small\setlength{\tabcolsep}{5pt}
\caption{Mean number of non-reference Schmidt weights above each relative threshold
$u$ for \FlagIsomer{}. Each pair of columns compares the first-order prediction
(Pred.) with the count from the saved DMRG state of bond dimension $D$.}
\label{tab:response-counts}
\begin{tabular}{@{}lrrrrrrr@{}}
\toprule
 & & \multicolumn{2}{c}{$u=10^{-2}$} & \multicolumn{2}{c}{$u=10^{-3}$} & \multicolumn{2}{c}{$u=10^{-4}$} \\
\cmidrule(lr){3-4}\cmidrule(lr){5-6}\cmidrule(l){7-8}
Basis & $D$ & Pred. & DMRG & Pred. & DMRG & Pred. & DMRG \\
\midrule
OO & 800 & 8.9 & 9.0 & 36.4 & 40.4 & 96.5 & 135.5 \\
$\Fsix$, natural-orbital reference & 400 & 2.7 & 3.8 & 28.5 & 27.0 & 86.8 & 90.8 \\
\bottomrule
\end{tabular}

\end{table}

\section{Controls of the basis construction}
\label{sec:si-controls}
\Cref{tab:ablation} follows the construction of the RC basis on \FlagIsomer{}.
The LUO row comes from our later comparison of orbital bases with the same solver
(\cref{tab:scaling}), in which we restarted DMRG in the final RC basis. The
remaining rows and the controls below use the agents' programs and records for
\FlagIsomer{} unless otherwise stated. All energies are those of stored states.

\begin{table}[!htbp]
\centering
\small\setlength{\tabcolsep}{4.2pt}
\caption{Energies of matrix product states in the orbital bases along the construction on spin isomer \FlagIsomer{}, in
Hartree and shifted by $22140$~Hartree. Rows 1--6 are optimized by the same program and schedule from the reference
product state of each basis; the final two rows incorporate fixed-MPS orbital relaxation (step~6 of \cref{alg:rc}).
LUO: localized unrestricted orbitals and chain ordering of Ref.~\cite{zhai2026}. Orbital-optimized DMRG basis: three
cycles of DMRG at $D=100$ and orbital optimization at fixed MPS. $F_6$: the orbitals that minimize the functional of
\cref{eq:criterion} for the given reference. Orbital ordering: step~5 of \cref{alg:rc}.}
\label{tab:ablation}
\begin{tabular}{@{}lrrrrr@{}}
\toprule
Orbital basis & $D=25$ & $D=50$ & $D=100$ & $D=200$ & $D=400$ \\
\midrule
LUO orbitals of Ref.~\cite{zhai2026} & $-0.0925$ & $-0.1802$ & $-0.2403$ & $-0.2839$ & $-0.3144$ \\
Localized Hartree--Fock orbitals & $-0.1611$ & $-0.2152$ & $-0.2614$ & $-0.2953$ & $-0.3221$ \\
Orbital-optimized DMRG basis & $-0.2114$ & $-0.2601$ & $-0.2990$ & $-0.3267$ & $-0.3476$ \\
$F_6$, Hartree--Fock reference & $-0.2269$ & $-0.2699$ & $-0.3017$ & $-0.3280$ & $-0.3485$ \\
$F_6$, natural-orbital reference & $-0.2279$ & $-0.2741$ & $-0.3069$ & $-0.3335$ & $-0.3536$ \\
\quad + orbital ordering & $-0.2390$ & $-0.2804$ & $-0.3118$ & $-0.3375$ & $-0.3565$ \\
\quad + orbital optimization at $D=200$ &  &  &  & $-0.3408$ & $-0.3588$ \\
\quad + the same at $D=400$: the RC basis &  &  &  &  & $-0.3593$ \\
\bottomrule
\end{tabular}

\end{table}

\paragraph{Energy changes during construction.}
At $D=400$, minimizing $\Fsix$ with the UHF reference reduced the score from
\FUHFStart{} to \FUHFOpt{} and gave an energy \AblCriterion~\mHa{} below OO.
With the natural-orbital reference the score fell from \FNOStart{} to \FNOOpt{},
then to \FPlaced{} after simulated annealing. After the two orbital relaxations,
the energy was \AblTotal~\mHa{} below OO, \AblTotalLoc~\mHa{} below split-localized
UHF orbitals in mutual-information order and \AblTotalLUO~\mHa{} below LUO.

At $D=200$, before placement and relaxation, the maximum of $w_1/w_0$ over all
cuts was \MechChanOO{} for OO and \MechChanNO{} after minimizing $\Fsix$ with the
natural-orbital reference (\cref{fig:mechanism}c).

\paragraph{The state that supplies the natural orbitals.} Step~2 of \cref{alg:rc} takes the reference from the natural
orbitals of a state of $D=400$. \Cref{tab:controls} repeats the construction, without orbital ordering, with the natural
orbitals of states of smaller bond dimension. At $D=200$ the natural-orbital reference lies \PilotGainFifty, \PilotGainHundred{}
and \PilotGainFourH~\mHa{} below the Hartree--Fock reference for states of $D=50$, $100$ and $400$: the gain grows with
the quality of the state, and a state of $D=50$ already gives half of it.

\paragraph{Construction without any package.} For the \FlagIsomer{} basis in version~1, we computed
the $D=400$ pilot state in an orbital-optimized basis whose first sweeps and density matrices
used \texttt{block2} (\cref{sec:si-start}). In the
control every step runs on our own programs: Hartree--Fock, coupled cluster, the criterion with the Hartree--Fock
reference, DMRG to $D=\PackageFreePilotD$ in that basis, its natural orbitals, coupled cluster for the new reference, and
the criterion again. After one orbital optimization at $D=200$, its energy at $D=400$ lies \PackageFreeGain~\mHa{}
below the same step of the discovery run (\cref{tab:controls}).

\paragraph{Matched convergence.} The stored $D=400$ states in the orbital-optimized basis and in the RC basis were
continued by three sweeps without noise, with a Davidson tolerance of $10^{-7}$. The RC basis lies
\MatchedGapBefore~\mHa{} lower before and \MatchedGapAfter~\mHa{} lower after, and the last sweep changes neither
energy by more than \MatchedDriftMax~\mHa: the gain comes from the basis. Independent runs of one
protocol scatter by \RunScatterMin{} to \RunScatterMax~\mHa{} (orbital-optimized basis, $D=50$ to $200$).

\paragraph{The Hartree--Fock solution.} \Cref{tab:meanfield} repeats the construction from eight broken-symmetry
Hartree--Fock solutions. The DMRG energies at $D=100$ span \MeanFieldLossMax~\mHa{} and follow the order of the CCSD(T) energies of the solutions and not
that of their Hartree--Fock energies: two solutions within \MeanFieldLowUHFGapMax~\mHa{} of the lowest Hartree--Fock
energy end at least \MeanFieldLowUHFLossMin~\mHa{} above it, and two further solutions of the isomer of the record,
with other ferrous sites, end \MeanFieldSameIsomerLoss~\mHa{} above. Hence the starting determinants of origin C and R
are chosen by a coupled-cluster energy (\cref{sec:si-start}).

\paragraph{References from the coupled-cluster singles.} We rotated the Hartree--Fock
determinant once by $T_1$ and then iterated to the Brueckner determinant, for which both
$T_1$ norms were \BruecknerTOne{}. The two references gave $\Fsix=\BruecknerFOnce{}$
and $\BruecknerF{}$, respectively, compared with \FNOOpt{} for the natural-orbital
reference. At $D=25$ both gave higher DMRG energies. At $D=50$ we tested only the
Brueckner determinant against the natural-orbital reference. Across these three comparisons
the energy increase was \BruecknerLossMin{} to \BruecknerLossMax~\mHa{}
(\cref{tab:controls}). This is why we compare references by DMRG energy in \cref{sec:ablation}.

\begin{table}[ht]
\centering
\small\setlength{\tabcolsep}{4.5pt}
\caption{Controls of the reference, isomer \FlagIsomer: DMRG energies of stored states of the discovery run in the
basis that minimizes the criterion for the given reference, without orbital ordering, in Hartree and shifted by
$22140$~Hartree. $F_6$: the minimized criterion, where it is the criterion of \cref{eq:criterion}. The first two rows
are those of \cref{tab:ablation}; the states of $D=100$ and $D=50$ are computed in the basis of the first row.
\textsuperscript{a}Every step with our own programs, natural orbitals of a $D=\PackageFreePilotD$ state, criterion with
$p=2$ and a weight of $0.25$ on the singles; the two rows below it compare this construction with the same step of the
discovery run after one orbital optimization at $D=200$.}
\label{tab:controls}
\begin{tabular}{@{}lrrrrrr@{}}
\toprule
Reference of the criterion & $F_6$ & $D=25$ & $D=50$ & $D=100$ & $D=200$ & $D=400$ \\
\midrule
Hartree--Fock determinant & $0.538$ & $-0.2269$ & $-0.2699$ & $-0.3017$ & $-0.3280$ & $-0.3485$ \\
Natural orbitals of the $D=400$ state & $0.314$ & $-0.2279$ & $-0.2741$ & $-0.3069$ & $-0.3335$ & $-0.3536$ \\
Natural orbitals of a $D=100$ state &  & $-0.2287$ & $-0.2748$ & $-0.3061$ & $-0.3317$ &  \\
Natural orbitals of a $D=50$ state &  & $-0.2284$ & $-0.2721$ & $-0.3044$ & $-0.3307$ &  \\
\midrule
Package-free construction\textsuperscript{a} &  & $-0.2323$ & $-0.2769$ & $-0.3083$ & $-0.3341$ &  \\
\quad + orbital optimization at $D=200$ &  &  &  &  & $-0.3380$ & $-0.3566$ \\
\quad the same step of the discovery run &  &  &  &  & $-0.3372$ & $-0.3562$ \\
\midrule
Determinant rotated once by $T_1$ & $0.309$ & $-0.2183$ &  &  &  &  \\
Brueckner determinant & $0.292$ & $-0.2131$ & $-0.2663$ &  &  &  \\
\bottomrule
\end{tabular}

\end{table}

\begin{table}[ht]
\centering
\small
\caption{The construction from eight broken-symmetry Hartree--Fock solutions: energy above that of the first row in
\mHa, for the Hartree--Fock energy, the CCSD(T) energy (from an external package, as a diagnostic only) and the DMRG
energy at $D=100$ in the basis built from that solution with our own programs (natural orbitals of a $D=100$ state).
Starting density: the key of our Hartree--Fock program, with \texttt{d} the irons of spin down, \texttt{f} the irons
with one more minority-spin $d$ electron and \texttt{m}, where given, the $\alpha$ and $\beta$ $d$ electrons of
molybdenum; numbering of our programs (\cref{tab:isomers}). The first row is the starting determinant of the record
state.}
\label{tab:meanfield}
\begin{tabular}{@{}llrrr@{}}
\toprule
Isomer & Starting density & UHF & CCSD(T) & DMRG, $D=100$ \\
\midrule
BS7-235 & \texttt{d345\_f247} & $0.0$ & $0.0$ & $0.0$ \\
BS7-235 & \texttt{d345\_f135\_m03} & $4.4$ & $0.0$ & $1.1$ \\
BS8-237 & \texttt{d346\_f235} & $6.6$ & $3.4$ & $3.0$ \\
BS8-236 & \texttt{d347\_f257} & $7.1$ & $5.8$ & $7.3$ \\
BS10-147 & \texttt{d126\_f467} & $0.9$ & $7.8$ & $10.5$ \\
BS10-146 & \texttt{d127\_f167\_m03} & $0.8$ & $11.1$ & $10.6$ \\
BS7-235 & \texttt{d345\_f246} & $6.3$ & $13.0$ & $18.4$ \\
BS9-145 & \texttt{d125\_f137} & $2.0$ & $20.4$ & $30.6$ \\
\bottomrule
\end{tabular}

\end{table}

\paragraph{Small exact instances.} The construction was tested on fragments cut from the model, with \FragOrbMin{}
to \FragOrbMax{} orbitals, whose ground states are known exactly; the recipe was fixed in code before any result. For each fragment and orbital basis the exact state is truncated to bond dimension $D$, and
\cref{tab:fragments} gives the error of the energy. Where one determinant dominates (the first two fragments),
localized Hartree--Fock orbitals lower the error of the given local orbitals about threefold, and the criterion lowers
it again, by a factor between $1.3$ and $6$. The natural-orbital reference brings no systematic gain on fragments of
this size: it lowers the error in four of the eight entries and raises it in the other four.
For two antiferromagnetic pairs with correlation energies of 1 to 2~\mHa{},
the RC construction gave no further improvement over localized Hartree--Fock
orbitals. For the two-iron singlet in a spin-free environment, the Hartree--Fock
determinant has weight \FragSingletWeight{}. With the natural-orbital reference,
the error exceeded four times that of the original local orbitals at every $D$ tested.

For \FlagIsomer{} with the natural-orbital reference, the first-order estimate
$\west=1/(1+\max_b \Cb)$ of the minimum reference weight was \WEstFlag{},
compared with \WTrueFlag{} measured at $D=200$. The estimate remained high
even for frustrated configurations, so we ranked candidate bases by their DMRG
energies at $D\le 400$ (\cref{sec:si-screening}).

\begin{table}[ht]
\centering
\small
\caption{Small exact instances: error $E_D - E_{\mathrm{exact}}$ in \mHa{} of the state of bond dimension $D$ obtained
by truncating the exact ground state, in four orbital bases (digits as in the notes of the run). $F_6$: the basis that
minimizes the criterion for the Hartree--Fock or the natural-orbital reference.}
\label{tab:fragments}
\begin{tabular}{@{}lrrrr@{}}
\toprule
Fragment and orbital basis & $D=4$ & $D=8$ & $D=16$ & $D=32$ \\
\midrule
\multicolumn{5}{@{}l}{One iron centre (16 orbitals)} \\
\quad given local orbitals & $134$ & $72.5$ & $13.8$ & $0.18$ \\
\quad localized Hartree--Fock orbitals & $37.2$ & $20.7$ & $5.15$ & $0.070$ \\
\quad $F_6$, Hartree--Fock reference & $13.2$ & $4.04$ & $0.89$ & $0.040$ \\
\quad $F_6$, natural-orbital reference & $10.7$ & $4.28$ & $0.63$ & $0.056$ \\
\addlinespace
\multicolumn{5}{@{}l}{Iron centre with the carbide (18 orbitals)} \\
\quad given local orbitals & $239$ & $178$ & $88.2$ & $28.1$ \\
\quad localized Hartree--Fock orbitals & $84.7$ & $53$ & $27.7$ & $9.36$ \\
\quad $F_6$, Hartree--Fock reference & $66$ & $32.2$ & $13.6$ & $4.67$ \\
\quad $F_6$, natural-orbital reference & $61.3$ & $37.6$ & $13.9$ & $4.15$ \\
\addlinespace
\multicolumn{5}{@{}l}{Two-iron singlet, spin-free (13 orbitals)} \\
\quad given local orbitals & $102$ & $80$ & $31.9$ & $4.6$ \\
\quad localized Hartree--Fock orbitals & $38.7$ & $44$ & $18.5$ & $6.17$ \\
\quad $F_6$, Hartree--Fock reference & $129$ & $184$ & $141$ & $32$ \\
\quad $F_6$, natural-orbital reference & $425$ & $490$ & $271$ & $196$ \\
\bottomrule
\end{tabular}

\end{table}

\begin{table}[ht]
\centering
\small\setlength{\tabcolsep}{4.1pt}
\caption{Controlled same-solver orbital-basis comparison on spin isomers \FlagIsomer{} and \PrevIsomer{}, in Hartree and
shifted by $22140$~Hartree. Every curve starts from the reference product state of the respective basis ($D = 25$--$400$:
four sweeps per $D$ in \texttt{dmrg\_small.py}, double-precision expectation contraction; $D = 600$--$1{,}600$:
single-GPU \texttt{dmrg\_large.py} certified from the raw FCIDUMP by \texttt{certificate.py} in double precision, with
the bond-38 operator only;
\texttt{OO(D=100)} from \cref{tab:ablation}; \PrevIsomer{} RC at $D = 600, 800$ from the certified ladder of
\cref{tab:energies}). Equal-energy bond-dimension ratios $D / D_{\mathrm{eq}}^{\mathrm{RC}}$ interpolate the RC curve
linearly in $\log D$. \textsuperscript{r}\startrefnote.}\label{tab:scaling}
\begin{tabular}{@{}lrrrrrrr@{}}
\toprule
Isomer & $D$ & LUO & Loc.\ + MI & OO($D{=}100$) & RC & $D / D_{\mathrm{eq}}^{\mathrm{RC}}$ (LUO) & $D / D_{\mathrm{eq}}^{\mathrm{RC}}$ (Loc.) \\
\midrule
BS7-235 & 25 & $-0.092530$ & $-0.160047$ & $-0.211400$ & $-0.246497$ & --- & --- \\
 & 50 & $-0.180222$ & $-0.215984$ & $-0.260100$ & $-0.286385$ & --- & --- \\
 & 100 & $-0.240343$ & $-0.261403$ & $-0.299000$ & $-0.316858$ & --- & $3.09$ \\
 & 200 & $-0.283918$ & $-0.295165$ & $-0.326700$ & $-0.341519$ & $4.18$ & $3.28$ \\
 & 400 & $-0.314367$ & $-0.322061$ & $-0.347571$ & $-0.359660$ & $4.23$ & $3.46$ \\
 & 600 & $-0.328410$ & $-0.334229$ & $-0.357513$ & $-0.367785$ & $4.34$ & $3.68$ \\
 & 800 & $-0.338548$ & $-0.343566$ & $-0.364321$ & $-0.373144$ & $4.35$ & $3.70$ \\
 & 1{,}200 & $-0.350146$ & $-0.354576$ & $-0.372318$ & $-0.379480$ & $4.32$ & $3.64$ \\
 & 1{,}600 & $-0.357568$ & $-0.361385$ & $-0.377196$ & $-0.383431$ & $4.33$ & $3.67$ \\
\midrule
BS8-237\textsuperscript{r} & 25 & $-0.103633$ & $-0.170943$ & --- & $-0.234147$ & --- & --- \\
 & 50 & $-0.187982$ & $-0.227088$ & --- & $-0.275858$ & --- & --- \\
 & 100 & $-0.244513$ & $-0.267871$ & --- & $-0.309793$ & $3.37$ & $2.28$ \\
 & 200 & $-0.285681$ & $-0.299381$ & --- & $-0.334843$ & $3.27$ & $2.47$ \\
 & 400 & $-0.316895$ & $-0.325267$ & --- & $-0.354174$ & $3.29$ & $2.61$ \\
 & 600 & $-0.330771$ & $-0.337128$ & --- & $-0.365465$ & $3.36$ & $2.76$ \\
 & 800 & $-0.340859$ & $-0.346172$ & --- & $-0.371148$ & $3.22$ & $2.66$ \\
\bottomrule
\end{tabular}

\end{table}

\paragraph{Matching energies with the same solver.}
In \cref{tab:scaling} we froze each basis and restarted DMRG from its product state.
On \FlagIsomer{}, this restart increased the RC energy advantage over LUO at $D=400$
from \AblTotalLUO{} to \SameSolverLUOGainFourH~\mHa{}. At $D=\SameSolverLUODTop$ the
advantage was \SameSolverLUOGainTop~\mHa{}. To match each LUO energy we interpolated
the RC energy linearly in $\log D$. The ratios in \cref{sec:ablation} use LUO
$D=400$ to $\SameSolverLUODTop$ on \FlagIsomer{} and $D=100$ to
$\SameSolverLUOEightEDTop$ on \PrevIsomer{}. For \PrevIsomer{} we used a single
annealing run without screening.

\paragraph{Additional comparisons on \FlagIsomer{}.}
At $D=400$, the LUO energy exceeded that in the split-localized UHF orbitals in
mutual-information order by \SameSolverLocMinusLUOFourH~\mHa{}. Against the latter basis,
the RC basis reduced the bond dimension at equal energy by factors of
\SameSolverRatioLocMin{} to \SameSolverRatioLocMax{} (\cref{tab:scaling}).
For the comparison with OO we used the RC trajectory starting from the last row of
\cref{tab:ablation} at $D=400$. Its energy advantage narrowed from \ProdGainFirst~\mHa{}
at $D=400$ to \ProdGainLast~\mHa{} at $D=\SameSolverLUODTop$. Interpolating this trajectory,
including the intermediate construction steps at smaller $D$, gives ratios of
\SameSolverRatioOOMin{} to \SameSolverRatioOOMax{} against OO. The LUO comparison uses
the separate RC run from the product state in \cref{tab:scaling}.

\paragraph{Against the published calculations in the same orbitals.} The LUO orbitals and site order of the same-solver
comparison are the files of the $D=5{,}000$ calculations of Ref.~\cite{zhai2026} for the two isomers, so the energies
along the forward schedules of those calculations give the same comparison with their program in place of ours
(\cref{tab:forward}). At the bond dimensions that both programs cover in the LUO orbitals ($D=100$ to $1{,}500$ on
\FlagIsomer, $D=100$ to $500$ on \PrevIsomer), ours gives energies \FwdDiffLUOMin{} to \FwdDiffLUORestMax~\mHa{} below
theirs, and \FwdDiffLUOMax~\mHa{} below at $D=100$ on \PrevIsomer, so the same-solver comparison uses the lower LUO curve. Read against our RC curves, their energies at
$D=1{,}000$ to $5{,}000$ are reached at bond dimensions \FwdRatioLUOMin{} to \FwdRatioLUOMax{} times smaller on
\FlagIsomer{} and, at $D=2{,}000$ to $5{,}000$, \FwdRatioLUOEightEMin{} to \FwdRatioLUOEightEMax{} times smaller on
\PrevIsomer; the ratio decreases slowly as $D$ grows, as it does between \cref{tab:scaling} and \cref{tab:curve}. The
two kinds of energy differ: theirs are printed inside the sweep, for two sites, after four one-way sweeps with noise at
each bond dimension and, at $D=5{,}000$ only, four more without noise; ours are double-precision energies of stored
states.

Cubing the equal-energy ratios estimates the ratio of operations per one-way pass at fixed
system size. The operation counts in Ref.~\cite{zhai2026} grow as $D^{\FlopExponentPublished}$.
For \FlagIsomer{} and \PrevIsomer{}, respectively, the estimated ratios of LUO to RC operations
are \SameSolverCostLUOMin{}--\SameSolverCostLUOMax{} and
\SameSolverCostLUOEightEMin{}--\SameSolverCostLUOEightEMax{} with the same solver,
and \FwdCostLUOMin{}--\FwdCostLUOMax{} and \FwdCostLUOEightEMin{}--\FwdCostLUOEightEMax{}
using the published forward sweeps.

\begin{table}[ht]
\centering
\small\setlength{\tabcolsep}{4.3pt}
\caption{Energies in the LUO orbitals of Ref.~\cite{zhai2026} against the bond dimension, in Hartree and shifted by
$22140$~Hartree: along the forward schedule of their $D=5{,}000$ calculations (the last one-way sweep at each $D$, of
four, or of eight at $D=5{,}000$; from their published output files) and from our program (\cref{tab:scaling}; interpolated linearly in
$\log D$ where their $D$ is not one of ours). Diff.: ours minus theirs, in \mHa. $D_{\mathrm{eq}}^{\mathrm{RC}}$: the
bond dimension at which our RC curve of the isomer has their energy, linear in $\log D$ between its points (the RC
curve of \cref{tab:scaling} for \FlagIsomer; for \PrevIsomer{} the certified ladder of \cref{tab:energies}, preceded by
the $D=400$ energy at the end of the basis construction), given from $D=1{,}000$ on; cubed:
$(D/D_{\mathrm{eq}}^{\mathrm{RC}})^3$. \textsuperscript{r}\startrefnote.}\label{tab:forward}
\begin{tabular}{@{}lrrrrrrr@{}}
\toprule
 & & \multicolumn{3}{c}{LUO orbitals, energy at $D$} & \multicolumn{3}{c}{RC basis at equal energy} \\
\cmidrule(lr){3-5}\cmidrule(l){6-8}
Isomer & $D$ & Ref.~\cite{zhai2026} & this work & diff. & $D_{\mathrm{eq}}^{\mathrm{RC}}$ & $D / D_{\mathrm{eq}}^{\mathrm{RC}}$ & cubed \\
\midrule
BS7-235 & 100 & $-0.240251$ & $-0.240343$ & $-0.09$ & --- & --- & --- \\
 & 250 & $-0.293128$ & $-0.293720$ & $-0.59$ & --- & --- & --- \\
 & 500 & $-0.321721$ & $-0.322096$ & $-0.37$ & --- & --- & --- \\
 & 1{,}000 & $-0.344410$ & $-0.344931$ & $-0.52$ & 223 & $4.48$ & $90$ \\
 & 1{,}500 & $-0.355731$ & $-0.355903$ & $-0.17$ & 344 & $4.36$ & $83$ \\
 & 2{,}000 & $-0.362651$ & --- & --- & 464 & $4.31$ & $80$ \\
 & 3{,}000 & $-0.370960$ & --- & --- & 711 & $4.22$ & $75$ \\
 & 4{,}000 & $-0.376232$ & --- & --- & 975 & $4.10$ & $69$ \\
 & 5{,}000 & $-0.380177$ & --- & --- & 1{,}262 & $3.96$ & $62$ \\
\midrule
BS8-237\textsuperscript{r} & 100 & $-0.241224$ & $-0.244513$ & $-3.29$ & --- & --- & --- \\
 & 250 & $-0.295052$ & $-0.295730$ & $-0.68$ & --- & --- & --- \\
 & 500 & $-0.323874$ & $-0.324531$ & $-0.66$ & --- & --- & --- \\
 & 2{,}000 & $-0.365070$ & --- & --- & 589 & $3.39$ & $39$ \\
 & 3{,}000 & $-0.373314$ & --- & --- & 913 & $3.28$ & $35$ \\
 & 4{,}000 & $-0.378467$ & --- & --- & 1{,}260 & $3.18$ & $32$ \\
 & 5{,}000 & $-0.382348$ & --- & --- & 1{,}661 & $3.01$ & $27$ \\
\bottomrule
\end{tabular}

\end{table}

The comparison in \cref{sec:results-discovery} uses the separate forward calculation
of Zhai et al.~\cite{zhai2026} on \FlagIsomer{} up to $D=\DPrev$.
At $D=\DFwdCampaign$, their \href{https://github.com/hczhai/femoco-scripts-2026/blob/28840a40fb834053f66ee5c1c5be4398f59af034/06-FEMOCO-LLDUC/02-UDMRG-25/10-fm-dmrg-18k-25.out#L560-L644}{run log}
reports a two-site energy of \EFwdCampaign~Ha on the fourth and last one-way pass
at that bond dimension. We compare this value with the double-precision energy of
our saved $D=\DCampaign$ state.

\section{The spin isomers of the LLDUC model}
\label{sec:si-isomers}
\Cref{tab:isomers} lists the \NIsomers{} spin isomers with the lowest published energy of each~\cite{zhai2026} and
the lowest certified energy of this work (\cref{sec:si-start}); for the two isomers whose RC basis was chosen by
screening, it gives the energy at $D=\DSurvey$ in that basis, and \cref{sec:si-screening} those of the single-seed
construction.

{\small\setlength{\tabcolsep}{5pt}
\begin{longtable}{@{}llrrcrrr@{}}
\caption{The spin isomers of the LLDUC model, ordered by the published energy; names as in the main text of
Ref.~\cite{zhai2026}, with the names of its tables in parentheses. Fe down: the iron centres of the starting
determinant whose spins point down, in the numbering of our programs, whose $\mathrm{Fe}_1$ to $\mathrm{Fe}_7$ are the
centres \FeNumbering{} of the conventional numbering used in the names. Start: where the starting determinant comes
from. U, C: our own search, the stable Hartree--Fock solution of lowest Hartree--Fock energy (U) or of lowest
coupled-cluster energy among the lowest ones (C). R: \startrefnote; R\textsuperscript{$\dagger$}: the same starting
determinant in an RC basis chosen among candidate RC bases by their energies at $D\le 400$ (\cref{sec:isomers}; the
energies in the basis of the single-seed construction are given in \cref{sec:si-screening}). \PrevIsomer{} is listed
from both of its starting determinants. Diff.: this work minus published, in \mHa; a negative difference means that
ours is lower.}\label{tab:isomers}\\
\toprule
Isomer & Fe down & Published (Ha) & $D$ & Start & This work (Ha) & $D$ & Diff. \\
\midrule
\endfirsthead
\toprule
Isomer & Fe down & Published (Ha) & $D$ & Start & This work (Ha) & $D$ & Diff. \\
\midrule
\endhead
\bottomrule
\endfoot
BS8-237 (BS8-E) & 3, 4, 6 & $-22140.396133$ & 18{,}000 & U & $-22140.395459$ & 6{,}500 & $+0.674$ \\
 & & &  & R & $-22140.398639$ & 9{,}000 & $-2.506$ \\
BS7-235 (BS7-C) & 3, 4, 5 & $-22140.394853$ & 18{,}000 & U & $-22140.399466$ & 9{,}000 & $-4.613$ \\
BS8-236 (BS8-F) & 3, 4, 7 & $-22140.386193$ & 8{,}000 & C & $-22140.386734$ & 2{,}800 & $-0.541$ \\
BS10-146 (BS10-B) & 1, 2, 7 & $-22140.385609$ & 8{,}000 & R & $-22140.388081$ & 2{,}800 & $-2.472$ \\
BS10-147 (BS10-A) & 1, 2, 6 & $-22140.380355$ & 5{,}000 & R & $-22140.386671$ & 2{,}800 & $-6.316$ \\
BS7-346 (BS7-A) & 2, 3, 7 & $-22140.375853$ & 5{,}000 & C & $-22140.383551$ & 2{,}800 & $-7.698$ \\
BS7-247 (BS7-B) & 2, 4, 6 & $-22140.370890$ & 5{,}000 & C & $-22140.381187$ & 2{,}800 & $-10.297$ \\
BS10-127 (BS10-F) & 1, 4, 6 & $-22140.370353$ & 5{,}000 & C & $-22140.379863$ & 2{,}800 & $-9.510$ \\
BS8-347 (BS8-B) & 2, 3, 6 & $-22140.369281$ & 5{,}000 & C & $-22140.377619$ & 2{,}800 & $-8.338$ \\
BS10-136 (BS10-D) & 1, 3, 7 & $-22140.368422$ & 5{,}000 & C & $-22140.378027$ & 2{,}800 & $-9.605$ \\
BS5-256 (BS5-E) & 4, 5, 7 & $-22140.367336$ & 5{,}000 & R & $-22140.372407$ & 2{,}800 & $-5.071$ \\
BS8-345 (BS8-A) & 2, 3, 5 & $-22140.367156$ & 5{,}000 & R & $-22140.373724$ & 2{,}800 & $-6.568$ \\
BS8-246 (BS8-D) & 2, 4, 7 & $-22140.366410$ & 5{,}000 & R & $-22140.376035$ & 2{,}800 & $-9.625$ \\
BS9-145 (BS9-A) & 1, 2, 5 & $-22140.366400$ & 5{,}000 & R & $-22140.373059$ & 2{,}800 & $-6.659$ \\
BS5-357 (BS5-C) & 3, 5, 6 & $-22140.366255$ & 5{,}000 & R & $-22140.374821$ & 2{,}800 & $-8.566$ \\
BS10-125 (BS10-E) & 1, 4, 5 & $-22140.366238$ & 5{,}000 & R & $-22140.374249$ & 2{,}800 & $-8.011$ \\
BS8-245 (BS8-C) & 2, 4, 5 & $-22140.365101$ & 5{,}000 & R & $-22140.373734$ & 2{,}800 & $-8.633$ \\
BS10-135 (BS10-C) & 1, 3, 5 & $-22140.363839$ & 5{,}000 & R & $-22140.371274$ & 2{,}800 & $-7.435$ \\
BS9-126 (BS9-C) & 1, 4, 7 & $-22140.359321$ & 5{,}000 & R & $-22140.364521$ & 2{,}800 & $-5.200$ \\
BS5-457 (BS5-A) & 2, 5, 6 & $-22140.358046$ & 5{,}000 & R\textsuperscript{$\dagger$} & $-22140.360577$ & 2{,}800 & $-2.531$ \\
BS9-137 (BS9-B) & 1, 3, 6 & $-22140.356186$ & 5{,}000 & R & $-22140.362925$ & 2{,}800 & $-6.739$ \\
BS5-367 (BS5-D) & 3, 6, 7 & $-22140.354539$ & 5{,}000 & R & $-22140.365261$ & 2{,}800 & $-10.722$ \\
BS2-234 (BS2) & 2, 3, 4 & $-22140.353921$ & 5{,}000 & R & $-22140.361975$ & 2{,}800 & $-8.054$ \\
BS4-356 (BS4-B) & 3, 5, 7 & $-22140.353577$ & 5{,}000 & R & $-22140.361600$ & 2{,}800 & $-8.023$ \\
BS4-257 (BS4-C) & 4, 5, 6 & $-22140.353227$ & 5{,}000 & R & $-22140.361796$ & 2{,}800 & $-8.569$ \\
BS3-124 (BS3-B) & 1, 2, 4 & $-22140.350934$ & 5{,}000 & R & $-22140.362699$ & 2{,}800 & $-11.765$ \\
BS5-267 (BS5-F) & 4, 6, 7 & $-22140.350530$ & 5{,}000 & R & $-22140.353607$ & 2{,}800 & $-3.077$ \\
BS6-167 (BS6-C) & 1, 6, 7 & $-22140.349788$ & 5{,}000 & R & $-22140.356978$ & 2{,}800 & $-7.190$ \\
BS3-134 (BS3-A) & 1, 2, 3 & $-22140.349340$ & 5{,}000 & R & $-22140.356640$ & 2{,}800 & $-7.300$ \\
BS6-156 (BS6-B) & 1, 5, 7 & $-22140.348310$ & 5{,}000 & R & $-22140.356123$ & 2{,}800 & $-7.813$ \\
BS4-467 (BS4-A) & 2, 6, 7 & $-22140.347444$ & 5{,}000 & R & $-22140.353288$ & 2{,}800 & $-5.844$ \\
BS5-456 (BS5-B) & 2, 5, 7 & $-22140.345641$ & 5{,}000 & R & $-22140.365673$ & 2{,}800 & $-20.032$ \\
BS6-157 (BS6-A) & 1, 5, 6 & $-22140.344611$ & 5{,}000 & R & $-22140.354544$ & 2{,}800 & $-9.933$ \\
BS3-123 (BS3-C) & 1, 3, 4 & $-22140.341913$ & 5{,}000 & C & $-22140.344602$ & 2{,}800 & $-2.689$ \\
BS1-567 (BS1) & 5, 6, 7 & $-22140.326568$ & 5{,}000 & R\textsuperscript{$\dagger$} & $-22140.337577$ & 2{,}800 & $-11.009$ \\

\end{longtable}
}

\paragraph{Local spins of the iron centres.}
We computed $n_\alpha-n_\beta$ on the five $d$ orbitals of each iron centre from
the one-particle density matrix. \Cref{tab:fespins} gives the values at $D=\DSurvey$
for all \NFrustrated{} frustrated configurations. We also measured the spins at
$D=600$, $800$, $1{,}200$, $1{,}600$ and $2{,}200$ for the \NLateCrossers{}
configurations in \cref{tab:fespins-ladder}, for \FeLadderOther{} and for
\ScreenedIsomers{} in their screened bases. In addition to these \NFeStates{}
states, we examined
\NFeRefStates{} states of \ScreenedNOIsomer{} in the standard basis.
In all \NFeStatesAll{} states, the signs of the iron spins agreed with the
starting configuration.

For \ScreenedNOIsomer{} in the standard basis, each local spin changed by at most
\FeRefFiveAMaxChange{} between $D=\DSurvey$ and $D=\BSFiveADFourK$.
A separate calculation of \FeOneSpinIsomer{} on another machine reproduced the
drop in the spin of $\mathrm{Fe}_1$ from $\FeOneSpinSixteenH$ at $D=1{,}600$
to $\FeOneSpinDropped$ after two sweeps at $D=2{,}200$.

\begin{table}[ht]
\centering
\small\setlength{\tabcolsep}{4.5pt}
\caption{Spins of the iron centres ($n_\alpha-n_\beta$ on the five $d$ orbitals of each centre) in the $D=\DSurvey$
states of the \NFrustrated{} frustrated isomers, in the order of \cref{tab:isomers}, with the certified energy of each
state in Hartree, shifted by $22140$~Hartree. The columns are in the numbering of our programs, as in
\cref{tab:isomers}: $\mathrm{Fe}_1$ to $\mathrm{Fe}_7$ are the centres \FeNumbering{} of the conventional numbering
used in the names of the isomers, so that the spin-down centres of BS4-257, for instance, are the columns
$\mathrm{Fe}_4$, $\mathrm{Fe}_5$ and $\mathrm{Fe}_6$. Bold: the centre whose spin is below \FeSmallBelow{} in magnitude. $\dagger$: RC basis chosen by screening (\cref{sec:si-screening}).}
\label{tab:fespins}
\begin{tabular}{@{}lrrrrrrrr@{}}
\toprule
Isomer & $E + 22140$ (Ha) & $\mathrm{Fe}_1$ & $\mathrm{Fe}_2$ & $\mathrm{Fe}_3$ & $\mathrm{Fe}_4$ & $\mathrm{Fe}_5$ & $\mathrm{Fe}_6$ & $\mathrm{Fe}_7$ \\
\midrule
BS5-256 & $-0.372407$ & $\mathbf{+2.44}$ & $+3.66$ & $+3.28$ & $-3.69$ & $-3.36$ & $+3.19$ & $-3.24$ \\
BS5-357 & $-0.374821$ & $+3.09$ & $+3.62$ & $-3.67$ & $\mathbf{+2.68}$ & $-3.36$ & $-3.23$ & $+3.17$ \\
BS5-457\textsuperscript{$\dagger$} & $-0.360577$ & $+3.59$ & $-3.57$ & $+3.66$ & $\mathbf{+2.05}$ & $-3.30$ & $-3.23$ & $+3.16$ \\
BS5-367 & $-0.365261$ & $\mathbf{+1.95}$ & $+3.60$ & $-3.65$ & $+3.68$ & $+3.28$ & $-3.21$ & $-3.27$ \\
BS4-356 & $-0.361600$ & $+3.72$ & $+3.50$ & $-3.66$ & $+3.42$ & $-3.40$ & $\mathbf{+2.50}$ & $-3.31$ \\
BS4-257 & $-0.361796$ & $+3.75$ & $+3.51$ & $+3.53$ & $-3.69$ & $-3.39$ & $-3.32$ & $\mathbf{+2.36}$ \\
BS3-124 & $-0.362699$ & $-3.68$ & $-3.55$ & $+3.64$ & $\mathbf{-2.40}$ & $+3.38$ & $+3.35$ & $+3.29$ \\
BS5-267 & $-0.353607$ & $+3.75$ & $+3.61$ & $+3.62$ & $-3.69$ & $\mathbf{+1.69}$ & $-3.31$ & $-3.30$ \\
BS3-134 & $-0.356640$ & $-3.75$ & $-3.42$ & $-3.41$ & $+3.72$ & $+3.47$ & $+3.38$ & $+3.36$ \\
BS4-467 & $-0.353288$ & $+3.23$ & $-3.43$ & $+3.52$ & $+3.48$ & $\mathbf{+2.69}$ & $-3.30$ & $-3.31$ \\
BS5-456 & $-0.365673$ & $\mathbf{+1.59}$ & $-3.50$ & $+3.65$ & $+3.68$ & $-3.26$ & $+3.19$ & $-3.20$ \\
BS3-123 & $-0.344602$ & $-3.41$ & $+3.53$ & $-3.47$ & $-3.39$ & $+3.42$ & $+3.36$ & $+3.37$ \\
BS1-567\textsuperscript{$\dagger$} & $-0.337577$ & $\mathbf{+1.90}$ & $+3.51$ & $+3.35$ & $+3.12$ & $-3.44$ & $-3.39$ & $-3.40$ \\
\bottomrule
\end{tabular}

\end{table}

\begin{table}[ht]
\centering
\footnotesize\setlength{\tabcolsep}{4.5pt}
\caption{Spins of the iron centres along the ladders of the \NLateCrossers{} isomers that fall below the published
$D=5{,}000$ energy only after a steep drop, from the states stored at the end of each bond dimension. Drop: decrease of
the certified energy from the preceding bond dimension, in \mHa. Bold: a spin that differs by at least \FeAbrupt{} from
its value at the preceding bond dimension. Columns in the numbering of our programs, as in \cref{tab:fespins}
($\mathrm{Fe}_1$ to $\mathrm{Fe}_7$ are the centres \FeNumbering{} of the conventional numbering).}
\label{tab:fespins-ladder}
\begin{tabular}{@{}lrrrrrrrrr@{}}
\toprule
Isomer & $D$ & Drop & $\mathrm{Fe}_1$ & $\mathrm{Fe}_2$ & $\mathrm{Fe}_3$ & $\mathrm{Fe}_4$ & $\mathrm{Fe}_5$ & $\mathrm{Fe}_6$ & $\mathrm{Fe}_7$ \\
\midrule
BS5-456 & 600 &  & $+3.49$ & $-3.68$ & $+3.52$ & $+3.28$ & $-3.47$ & $+3.02$ & $-3.38$ \\
 & 800 & $8.7$ & $+3.53$ & $-3.67$ & $+3.30$ & $+3.08$ & $-3.42$ & $+3.10$ & $-3.34$ \\
 & 1{,}200 & $11.2$ & $+3.55$ & $-3.65$ & $+3.00$ & $+3.06$ & $-3.37$ & $+3.15$ & $-3.30$ \\
 & 1{,}600 & $7.1$ & $+3.50$ & $-3.64$ & $+2.74$ & $+3.25$ & $-3.34$ & $+3.16$ & $-3.28$ \\
 & 2{,}200 & $15.7$ & $\mathbf{+1.73}$ & $-3.61$ & $\mathbf{+3.64}$ & $+3.72$ & $-3.29$ & $+3.19$ & $-3.22$ \\
 & 2{,}800 & $5.8$ & $+1.59$ & $-3.50$ & $+3.65$ & $+3.68$ & $-3.26$ & $+3.19$ & $-3.20$ \\
\midrule
BS5-367 & 600 &  & $+3.72$ & $+3.52$ & $-3.75$ & $+3.48$ & $+3.07$ & $-3.44$ & $-3.44$ \\
 & 800 & $6.1$ & $+3.72$ & $+3.50$ & $-3.74$ & $+3.42$ & $+3.05$ & $-3.42$ & $-3.42$ \\
 & 1{,}200 & $8.4$ & $+3.72$ & $+3.41$ & $-3.72$ & $+3.22$ & $+3.08$ & $-3.37$ & $-3.38$ \\
 & 1{,}600 & $11.2$ & $+3.69$ & $+3.10$ & $-3.71$ & $+2.89$ & $+3.23$ & $-3.31$ & $-3.33$ \\
 & 2{,}200 & $10.2$ & $\mathbf{+3.01}$ & $+3.11$ & $-3.70$ & $+3.32$ & $+3.26$ & $-3.26$ & $-3.30$ \\
 & 2{,}800 & $11.1$ & $\mathbf{+1.95}$ & $+3.60$ & $-3.65$ & $+3.68$ & $+3.28$ & $-3.21$ & $-3.27$ \\
\midrule
BS5-256 & 600 &  & $+3.75$ & $+3.49$ & $+3.61$ & $-3.78$ & $-3.53$ & $+2.95$ & $-3.47$ \\
 & 800 & $6.0$ & $+3.75$ & $+3.44$ & $+3.58$ & $-3.77$ & $-3.51$ & $+2.94$ & $-3.44$ \\
 & 1{,}200 & $10.5$ & $+3.75$ & $+3.34$ & $+3.13$ & $-3.76$ & $-3.45$ & $+3.04$ & $-3.38$ \\
 & 1{,}600 & $19.8$ & $+3.38$ & $+3.65$ & $\mathbf{+2.48}$ & $-3.71$ & $-3.40$ & $+3.21$ & $-3.30$ \\
 & 2{,}200 & $7.6$ & $+2.92$ & $+3.67$ & $+2.86$ & $-3.70$ & $-3.38$ & $+3.20$ & $-3.27$ \\
 & 2{,}800 & $4.9$ & $+2.44$ & $+3.66$ & $+3.28$ & $-3.69$ & $-3.36$ & $+3.19$ & $-3.24$ \\
\midrule
BS5-267 & 600 &  & $+3.75$ & $+3.60$ & $+3.58$ & $-3.77$ & $+2.90$ & $-3.42$ & $-3.47$ \\
 & 800 & $5.7$ & $+3.74$ & $+3.59$ & $+3.57$ & $-3.76$ & $+2.83$ & $-3.41$ & $-3.46$ \\
 & 1{,}200 & $7.0$ & $+3.74$ & $+3.58$ & $+3.56$ & $-3.74$ & $+2.74$ & $-3.39$ & $-3.44$ \\
 & 1{,}600 & $4.7$ & $+3.74$ & $+3.57$ & $+3.55$ & $-3.73$ & $+2.65$ & $-3.37$ & $-3.42$ \\
 & 2{,}200 & $4.8$ & $+3.74$ & $+3.57$ & $+3.54$ & $-3.72$ & $+2.51$ & $-3.35$ & $-3.40$ \\
 & 2{,}800 & $7.4$ & $+3.75$ & $+3.61$ & $+3.62$ & $-3.69$ & $\mathbf{+1.69}$ & $-3.31$ & $-3.30$ \\
\bottomrule
\end{tabular}

\end{table}

\section{State file format and checks for version~1}
\label{sec:si-format}
Concatenating the three parts of the version~1 release~\cite{release} in order
recovers the $D=\DFlag$ state of \FlagIsomer{}. The two $D=\DFlagNine$ states
in version~2~\cite{releasetwo} use the same format. Version~1 includes a standalone
NumPy reader and a full specification of the file layout in
\href{https://github.com/LlIishang/femoco-rc-upper-bound/blob/v1/STATE_FORMAT.md}{\texttt{STATE\_FORMAT.md}}.

\paragraph{Sites and sectors.}
File indices start at zero, so site $k$ corresponds to site $k+1$ in
\cref{sec:si-certificate}. Each sector of bond $b$ records the numbers of $\alpha$
and $\beta$ electrons on sites $0,\ldots,b-1$. The boundary sectors $(0,0)$ and
$(58,55)$ each have dimension one. A block of the site tensor $T_k$ connects
sectors of bonds $k$ and $k+1$ whose counts differ by the local occupation.

\paragraph{Local states and signs.} A site has four states, numbered $s=0,1,2,3$: $\ket{0}$,
$\ket{\alpha}=\cre{\alpha}\ket{0}$, $\ket{\beta}=\cre{\beta}\ket{0}$ and
$\ket{\alpha\beta}=\cre{\alpha}\cre{\beta}\ket{0}$. Hence $\cre{\beta}\ket{\alpha}=-\ket{\alpha\beta}$ and
$\ann{\beta}\ket{\alpha\beta}=-\ket{\alpha}$, and the other nonzero matrix elements of the four operators of a site
are $+1$. On the chain,
\begin{equation}
\ann{k\sigma} \;=\; \underbrace{P\otimes\dots\otimes P}_{k\ \text{factors}}\otimes\,\ann{\sigma}\otimes 1\otimes\dots\otimes 1,
\qquad P=\mathrm{diag}(1,-1,-1,1),
\end{equation}
which is the order of the creation operators in the basis states of \cref{sec:si-certificate}: increasing in the
spin-orbital index $2k+\sigma$, with $\sigma=0$ for $\alpha$ and $\sigma=1$ for $\beta$.

\paragraph{Orbitals and Hamiltonian.} Two arrays hold $U_\alpha$ and $U_\beta$, and a third the permutation $\pi$ of
\cref{sec:si-certificate}, which is the identity for the version~1 state. The orbital $\chi_p$, $p=0,\dots,K-1$, is orbital
number $p+1$ of the published file of integrals, which gives $h_{pq}$ and $(pq|rs)$ in chemists' notation with
eightfold symmetry. With the integrals of \cref{sec:si-energy}, the Hamiltonian in the orbitals of the state has the
form of \eqref{eq:hamiltonian} with spin-dependent integrals.

\paragraph{Reader checks.}
\Cref{tab:reader} gives reference values for the version~1 state and a five-orbital
test case. The occupation-string amplitude tests the block layout. To test the
fermionic signs and orbital transformations, we used five electrons
$(\Nalpha,\Nbeta)=(3,2)$, distinct orthogonal matrices $U_\alpha$ and $U_\beta$,
the permutation $\pi=(\FixturePerm)$ and an unnormalized MPS.
The MPO contraction and direct evaluation in the $4^5$-dimensional Fock space
agree to \FixtureAgree~Ha. Each of the \NMisreadings{} convention errors listed
in the file specification shifts the test energy by at least \MisreadingShiftMin~Ha.

\begin{table}[ht]
\centering
\small
\caption{Reference values for testing a reader of the version~1 state file~\cite{release}.}
\label{tab:reader}
\begin{tabular}{@{}lr@{}}
\toprule
\multicolumn{2}{@{}l}{Version~1 state} \\
\quad sites & $76$ \\
\quad blocks & $7{,}540$ \\
\quad stored numbers & $681{,}731{,}164$ \\
\quad largest bond dimension & $6{,}500$ \\
\quad largest number of sectors on a bond & $41$ \\
\quad largest deviation from right-orthonormality, sites $1$ to $K-1$ & \ensuremath{5.6\times10^{-15}} \\
\quad $\lVert T_0\rVert^2$ & $1.0000000000000002$ \\
\quad amplitude of the occupation string\textsuperscript{a} & $-0.5007829539698928$ \\
\addlinespace
\multicolumn{2}{@{}l}{The test case} \\
\quad $\braket{\psi}{\psi}$ & $1191.4257636082282$ \\
\quad $\bra{\psi}H\ket{\psi}/\braket{\psi}{\psi}$ (Ha) & $-10.401166428236122$ \\
\bottomrule
\end{tabular}

\par\smallskip
\begin{minipage}{0.94\linewidth}
\raggedright
\textsuperscript{a}At each site we followed the block with the largest partial
amplitude. The resulting occupation string has weight \DomDetWeight{} and reads\\
$s_0\dots s_{K-1}={}$\StateTestString.
\end{minipage}
\end{table}

\clearpage
\section{Agent contributions}
\label{sec:si-agents}

\begin{table}[!htbp]
\centering
\small
\caption{Roles of the AI systems. W1--W3 are the RC team's Claude Opus~5.5 workers.}
\label{tab:stages}
\begin{tabularx}{\linewidth}{@{}>{\raggedright\arraybackslash}p{0.215\linewidth}
  >{\raggedright\arraybackslash}X@{}}
\toprule
\multicolumn{2}{@{}l}{\textbf{During the search}} \\
\midrule
Claude Fable~5.2 (leader) &
Proposed penalizing the largest cut weights and built a reference determinant
from the natural orbitals of a $D=400$ DMRG state. Checked the predicted
Schmidt spectra against DMRG and chose the final basis. \\
\addlinespace
W1 &
Linked the singular values of each amplitude block to first-order Schmidt
coefficients, tested $\Fsix$ with CCSD doubles alone and relaxed the orbitals. \\
\addlinespace
W2 &
Found that the largest sum of pairwise mutual information across any cut
correlated strongly with DMRG energy (13 orderings, $D=50$). Optimized
virtual orbital placement and checked the method against exact solutions
for small systems. \\
\addlinespace
W3 &
Built the multi-GPU DMRG solver and ran it up to $D=\DCampaign$. \\
\addlinespace
GPT-6~Pro &
Derived the first-order Schmidt coefficients from the full matrix of crossing
amplitudes and showed how to estimate the discarded weight at fixed $D$. \\
\midrule
\multicolumn{2}{@{}l}{\textbf{After the search}} \\
\midrule
Codex &
Submitted and monitored jobs on H200 GPUs up to $D=\DFlagNine$. \\
\addlinespace
Claude Opus~5.5 &
Helped write screening scripts for \ScreenedUHFIsomer{} and \ScreenedNOIsomer{} (\cref{sec:si-screening}). \\
\addlinespace
Gemini~4 Carbon &
Wrote and submitted five jobs comparing bases with one solver (\cref{tab:scaling}). \\
\bottomrule
\end{tabularx}
\end{table}

\end{document}